\documentclass[11pt]{article}

\usepackage[a4paper,margin=1in]{geometry}

\usepackage{amsmath,amssymb,amsthm,mathtools,bm}
\usepackage{bbm}
\usepackage{xcolor}
\usepackage{hyperref}
\hypersetup{colorlinks=true, linkcolor=blue, citecolor=blue, urlcolor=blue}
\newcommand{\1}{\mathbbm{1}}

\newcommand{\M}{\mathcal{M}}

\newcommand{\esssup}{\operatorname*{ess\,sup}}
\usepackage{graphicx}

\usepackage{booktabs}
\usepackage{subcaption}
\usepackage{algorithm}
\usepackage{algpseudocode}

\makeatletter
\newcommand*{\centerfloat}{%
	\parindent \z@ \leftskip \z@ \@plus 1fil \@minus \textwidth \rightskip\leftskip \parfillskip
	\z@skip}
\makeatother

\newtheorem{theorem}{Theorem}

\newtheorem{lemma}[theorem]{Lemma}
\newtheorem{remark}[theorem]{Remark}

\newtheorem{proposition}[theorem]{Proposition}

\newtheorem{definition}[theorem]{Definition}
\newtheorem{assumption}[theorem]{Assumption}
\usepackage{natbib}
\bibpunct{(}{)}{,}{}{}{,}

\title{Swing options under waiting constraints}
\author{
Mustapha Regragui\thanks{Department of Mathematics, Computer Science and Statistics, Ghent University, 9000 Ghent, Belgium.\hfill \break Emails: mustapha.regragui@ugent.be; michele.vanmaele@ugent.be},\,
Mich{\`e}le Vanmaele\footnotemark[1],\,
Fred Espen Benth\thanks{Department of Data Science and Analytics, BI Norwegian Business School, N-0484 Oslo, Norway.\hfill\break Email: fred.e.benth@bi.no}
}

\begin{document}
	
	\maketitle
    \begin{abstract}
        This paper concerns the theoretical and numerical  investigation of swing options with waiting time constraints that depend on exercise decisions. We first establish the existence of an optimal exercise strategy under a Markovian jump-diffusion state process. We then characterise the option value through a coupled partial integro-differential equation and quasi-variational inequality (PIDE--QVI), and prove the existence and the comparison principle of the viscosity solution. Finally, a numerical valuation approach based on the dynamic Chebyshev method is developed, and numerical experiments illustrate how waiting time constraints can shape optimal exercise decisions.
    \end{abstract}
	\section{Introduction}
	Swing options are flexible energy contracts that allow their holder to purchase a commodity repeatedly over a prescribed time horizon. Moreover, the holder must decide not only when to exercise but also how much to exercise at each exercise time. These decisions are subject to operational restrictions, namely lower and upper bounds for each exercise, limits on the total volume exercised over the lifetime of the contract and waiting constraints after each exercise.
	
	Such flexibility is particularly valuable in electricity markets as electricity is difficult to store economically on a large scale and supply and demand must be balanced in short time. Consumers and producers are therefore exposed to short-term variations in demand, production outages, network congestion, renewable generation uncertainty, and abrupt movements in spot prices. Swing contracts allow their holders to adjust their purchases to the market conditions while respecting the  operational exposure of the supplier. 
	In particular, this paper studies an American type swing option with waiting times. After each exercise, the holder must wait for a determined period before being able to exercise again, and this waiting time may depend on the volume just purchased. This feature captures the fact that large withdrawals can create stronger system stress and should therefore be followed by longer periods of inactivity. Together with lower and upper exercise bounds and a cumulative volume constraint, this mechanism can provide a way to model operational limitations in electricity delivery contracts. Related contracts have been investigated in \cite{Zhang2010AnEP} and \cite{Dahlgren2005}. In the latter study, the contract is priced by solving a sequence of quasi-variational inequalities (QVIs).
	
	
	The \textit{first contribution} of this paper is the formulation of the swing option contract as a multiple optimal stopping problem under contractual constraints. Then, we prove the existence of an optimal exercise strategy by reducing the swing contract to a finite sequence of ordinary optimal stopping problems, using the Snell envelope theory developed by \cite{Karoui1981LesAP} and \cite{KobylanskiQuenez2012} and applied to swing options by \cite{CarmonaTouzi2008} and \cite{BenLatifa04072015}.
	
	The \textit{second contribution} of this paper is deriving the associated pricing dynamic under a two factor mean reverting electricity spot model with jumps, as in \cite{reSwing}. The resulting system is a coupled partial integro-differential equation and a quasi-variational inequality (PIDE--QVI), which can provide a basis for the numerical valuation of the option value and its Greeks by using, for example, a finite difference approach.

	
	The \textit{third contribution} of this paper is the study of the viscosity solution of the PIDE--QVI resulting problem, by proving that the viscosity characterisation and the comparison principle hold for our case.
	
	The \textit{fourth contribution} of this paper is the numerical valuation of the option value by means of the dynamic Chebyshev method, see \cite{cheb}, adapted to the setting of our swing option structure. Then, we study how the waiting time function affects the optimal strategy. We do not use, in this paper, the PIDE--QVI formulation to numerically price the option as it is left for future research.

	The remainder of the paper is organised as follows. Section 2 introduces the contract, the admissible exercise strategies, and the associated value function. Section 3 develops the recursive optimal stopping representation and proves the existence of an optimal strategy. Section 4 specifies the electricity price model and derives the associated PIDE--QVI, then tackles the viscosity characterisation and the comparison principle. Section 5 provides an algorithm to price the swing options in  our setting by using the dynamic Chebyshev method. Finally, Section 6 gives our conclusions.
	
	\section{Swing option formulation}
	
	We consider an American style swing option with the following properties:
	\begin{itemize}
		\item A strike $K$ for one unit of electricity and a maturity time $T$ of the contract.
		\item If the holder buys $a$ units, there is a waiting period $\tau(a)$ before being able to  exercise again, where
			$\tau$ satisfies Assumption \ref{assum:waiting}.
		\item In case of exercise, the holder must buy at least $\underline L$ and at most $\overline L$ units of electricity ($a\in [\underline L,\overline L]$).
		\item The total amount of bought electricity over the life time of the option $[0,T]$ must not exceed $M$.
	\end{itemize}
	
	The exercise constraints reflect the fact that electricity cannot be stored and must be balanced in real time. Actually, unrestricted or highly irregular exercise patterns would translate into costly short-term imbalances and increased exposure to intra-day and balancing markets. Waiting times therefore provide a contractual mechanism to smooth consumption decisions over time and to limit abrupt adjustments in delivered volumes.
	Volume dependent waiting further accounts for system stress induced by large withdrawals, while cumulative volume constraints ensure that overall delivery commitments remain predictable. These features allow the contract to offer flexibility to the buyer while preserving operational tractability for the supplier.
	
	Let $(\Omega, \mathcal{F},\mathbb{F}, \mathbb{P})$ be a complete     filtered probability space satisfying the usual conditions, with $\mathbb{P}$ the historical or real world probability measure and denote by $S$ an $\mathbb R^{d}$-valued process describing the underlying market state with $d\in \mathbb N^*$, adapted to the filtration $\mathbb F$. Exercising an amount $a\in[\underline L,\overline L]$ at time $t$ yields an immediate payoff $H(S_t,a)$, where $H$ is the payoff function, see Assumption \ref{assum:payoff}. Throughout Sections 2 and 3, $|\cdot|$ denotes the Euclidean norm on the state space when applied to a state vector.
	Denote by $Z$ the process of the amount $Z_{t}$ of energy bought up to time $t$. $Z$ is constant between two consecutive exercises. Upon an exercise of $a_t$ units:
	\begin{equation}\label{eq:q-jump}
		Z_{t}=Z_{t^-}+a_t,
		\qquad a_t\le M-Z_{t^-}.
	\end{equation}
	Denote by $\Gamma$ the process of the remaining waiting time $\Gamma_t\in [0,\infty[$ to exercise. If $\Gamma_t>0$, the holder must wait and if $\Gamma_t=0$ the holder can exercise. Thus, 
	$\Gamma_t$ follows the dynamics:
	\begin{equation}
		d\Gamma_t=-\1_{\Gamma_t>0}dt \quad \text{and } \Gamma_0=0,
	\end{equation}
	and upon an exercise of $a$ units, $\Gamma_{t^-}=0$ jumps to $\Gamma_{t}=\tau(a)> 0$, where $\tau$ is a chosen waiting time function, see Assumption \ref{assum:waiting}. We stress that $\Gamma_t=0$ does not necessarily mean that the holder should exercise but is only eligible to exercise.
	
	Let $\mathcal A(z,\gamma,t)$ be the set of admissible exercise strategies, starting from time $t$, with cumulative volume $Z_{t^{-}}=z$, and remaining waiting
	time $\Gamma_{t^-}=\gamma$ and consisting of the sequence $\pi=((\theta_k,a_k))_{k=1}^{m(\pi)}$ with $m(\pi)$ the number of exercises and 
	where each $\theta_k$ is a stopping time adapted to the filtration $\mathbb{F}$, each $a_k$ is $\mathcal F_{\theta_k}$-measurable, and
	\[
	\theta_1\ge t+\gamma,
	\]
	\[
	\theta_{k+1}\ge \theta_k+\tau(a_k),
	\]
	\[
	a_k\in A(Z_{\theta_k^-}), \, \Gamma_{\theta_k} = \tau(a_k),
	\]
	and
	\[
	Z_{\theta_k}=Z_{\theta_k^-}+a_k,
	\]
	where 
	\[
	A(z)= \begin{cases}
		[\underline L,\min(\overline L,M-z)] & \text{if} \ M-z\geq \underline L,\\
		\emptyset &\text{otherwise}. \
	\end{cases}
	\]
	
	For $\pi\in\mathcal A(z,\gamma,t)$, define the reward at time $t$ corresponding to the strategy $\pi$, with discount rate $r\geq0$:
    \begin{equation}\label{eq:J}
        \hat J_t(\pi;z,\gamma)
	=
	\mathbb E\left[
	\sum_{k=1}^{m(\pi)}
	e^{-r(\theta_k-t)}H(
	S_{\theta_k},a_k)
	\,\middle|\,\mathcal F_t
	\right],	
    \end{equation}
	with the convention $\hat J_t(\pi;z,\gamma)=0$ for $m(\pi)=0$, corresponding to no exercise.
	
	The value of the option, at time $t$ for a Markov state $S_t=s\in\mathbb R^{d}$ knowing that $z$ units have already been purchased and that the holder still has to wait for a period $\gamma$ before being able to exercise, is formulated as:
\begin{equation}
	v(s,z,\gamma,t)= \sup_{\pi\in \mathcal{A}(z,\gamma,t)}\mathbb{E}_{s,z,\gamma,t}\left[
	\sum_{k=1}^{m(\pi)}e^{-r(\theta_k-t)}H(S_{\theta_k},a_k)\right],
\end{equation}
where $\mathbb E_{s,z,\gamma,t}$ denotes expectation under the Markov family starting from $s$ at time $t$ with the given contractual state $(z,\gamma)$.

	The formulation above contains several familiar swing option models as special cases. If $\tau$ is a constant function,
	the waiting period is independent of the exercise quantity and one obtains a fixed waiting time contract, similarly to the cases studied in \cite{CarmonaTouzi2008,BenLatifa04072015, CALVOGARRIDO2016, CALVOGARRIDO201977}. Restricting the exercise to a prescribed temporal grid gives a Bermudian contract as in \cite{Kjaer,reSwing}.
	
	\section{Existence of an optimal exercise strategy}
	In this paper, we consider the following assumptions related to \textcolor{black}{the market state process $S$}, the payoff function $H$ and the waiting time function $\tau$.
	
	\begin{assumption}\label{assum:price}
		\begin{itemize}
\item $S$ is an $\mathbb R^{d}$-valued strong Markovian jump-diffusion process with c\`adl\`ag paths and is quasi-left continuous. The strong Markov property is understood with respect to $\mathbb F$ for the time-augmented process $(S_t,t)_t$.
            \item The transition law of $S$ is weakly continuous with respect to the initial state, initial time and evaluation time. Namely, for $(s_j,t_j,\varsigma_j)\to(s,t,\varsigma)$, with $0\leq t_j\leq \varsigma_j\leq T$,
\[
 S^{t_j,s_j}_{\varsigma_j}\longrightarrow S^{t,s}_\varsigma,
\]
in the weak sense and where $S^{t,s}$ denotes the process starting from state $s$ at time $t$.
			\item Let $q\geq 1$ be the order of the polynomial growth of the payoff function. There exists a $p>1$ such that, for $S_t=s$, 
			\[
			\mathbb E_{s,t}
			\left[
			\sup_{t\le \varsigma\le T}|S_\varsigma|^{pq}
			\right]
			\le C(1+|s|^{pq}).
			\]
		\end{itemize}
	\end{assumption}
	
	\begin{assumption}\label{assum:payoff}
		\begin{itemize}
			\item The payoff function $H:\mathbb R^{d}\times [\underline L,\overline L]\to\mathbb R$ is jointly upper semicontinuous in $(s,a)$.
\item The payoff has polynomial growth in $s$ of order $q\geq1$, uniformly with respect to $a$, namely
\[
 |H(s,a)|\leq C(1+|s|^q),\qquad
 (s,a)\in\mathbb R^{d}\times [\underline L,\overline L].
\]

		\end{itemize}
	\end{assumption}
	\begin{assumption}\label{assum:waiting}
		\begin{itemize}
			\item The waiting function $\tau$ is continuous and non-decreasing.
			\item The lower bound of the local constraints is strictly positive $\underline L>0$ as well as its corresponding  waiting time $\tau(\underline L)>0$.
		\end{itemize}
	\end{assumption}
	Assumption \ref{assum:price} on the market state holds, for instance, under the usual Lipschitz and polynomial growth conditions on the diffusion and jump coefficients of the price model, together with a jump intensity with bounded growth; in particular, they satisfy the assumptions of Theorem 3 in \cite{BassanCeci2002}. Assumption \ref{assum:payoff} on the regularity of the payoff function will be important to show some regularity properties of the option value, see Theorems \ref{thm:recursive-reward-regularity} and \ref{thm:exact-optimal-strategy}.
	

	Assumption \ref{assum:waiting} ensures that only finitely many exercises can occur.
	Indeed,
	as $\tau$ is non-decreasing and $\tau(\underline L)>0$, then every positive exercise is followed
	by a waiting period of at least $\tau(\underline L)$. Hence, the number of positive exercises is
bounded by
	\begin{equation}\label{eq:n-bound}
		n
		:=
		\min\left\{
		\left\lfloor\frac{M}{\underline L}\right\rfloor,
		\left\lfloor\frac{T}{\tau(\underline L)}\right\rfloor+1
		\right\}.
	\end{equation}
    
	The constant $C$ appearing in this paper is a generic constant and could change from line to line, unless stated otherwise. Moreover, Assumptions \ref{assum:price}, \ref{assum:payoff} and \ref{assum:waiting} are assumed to hold for the entire paper.

    For a stopping
	time $\sigma$, define the set
	\[
	\mathcal T_{\sigma,T}
	:=
	\{\theta:\theta\text{ is an }\mathbb F\text{-stopping time and }
	\sigma\le \theta\le T\}.
	\]
	In order to prove the existence of the optimal exercise strategy, we recall some crucial results from the literature related to the Snell envelope theory.

	\begin{definition}[USCE reward]
		Let $R=(R_t)_{0\le t\le T}$ be an $\mathbb F$-optional process. The associated reward family
		$(R_\theta)_{\theta\in\mathcal T_{0,T}}$ is called upper semicontinuous in expectation
		along stopping times, or USCE, if it is both left and right upper semicontinuous in
		expectation. Namely, for every stopping time $\theta$,
		\[
		\theta_m\uparrow \theta
		\quad\Longrightarrow\quad
		\limsup_{m\to\infty}\mathbb E[R_{\theta_m}]
		\le
		\mathbb E[R_\theta],
		\]
		and
		\[
		\theta_m\downarrow \theta
		\quad\Longrightarrow\quad
		\limsup_{m\to\infty}\mathbb E[R_{\theta_m}]
		\le
		\mathbb E[R_\theta].
		\]
	\end{definition}
	
	\begin{theorem}[Snell optimal stopping theorem]
		\label{thm:snell-mertens}
		Let $R=(R_t)_{0\le t\le T}$ be a non-negative optional process such that the family
		$(R_\theta)_{\theta\in\mathcal T_{0,T}}$ is USCE and
		\[
		\sup_{\theta\in\mathcal T_{0,T}}\mathbb E[R_\theta]<\infty.
		\]
		For every stopping time $\sigma\le T$, define
		\[
		Y_\sigma
		:=
		\operatorname*{ess\,sup}_{\theta\in\mathcal T_{\sigma,T}}
		\mathbb E[R_\theta\mid\mathcal F_\sigma].
		\]
		Then there exists an optimal stopping time $\theta_\sigma^*\in\mathcal T_{\sigma,T}$ such
		that
		\[
		Y_\sigma
		=
		\mathbb E[R_{\theta_\sigma^*}\mid\mathcal F_\sigma].
		\]
	\end{theorem}
	\begin{remark}
		Theorem \ref{thm:snell-mertens} is the optimal stopping theorem of
		\cite[Definition 2.2 and Theorem 2.9]{KobylanskiQuenez2012}. In the stronger case where
		the reward process is right-continuous and left-continuous in expectation, one recovers
		the classical Snell envelope result; see 
		\cite{Karoui1981LesAP}.
	\end{remark}
	We start with the following lemma which will be useful in the proof of Theorem \ref{thm:stopping-value-regularity} and \ref{thm:recursive-reward-regularity}.
	\begin{lemma}\label{lem:usce-from-qlc}
		Let the function 
		$h:\mathbb R^{d}\times[0,M]\times [0,T]\to[0,\infty[$ be upper semicontinuous and of polynomial growth of order $q\geq 1$, namely uniformly with respect to $(z,t)\in [0,M]\times[0,T]$, 
		\[
		0\le h(s,z,t)\le C(1+|s|^q).
		\]
		Then, for every fixed $z\in[0,M]$, the discounted reward family
		\[
		R_\theta:=e^{-r\theta}h(S_\theta,z,\theta),
		\qquad \theta\in\mathcal T_{0,T},
		\]
		is of class $(D)$ and is USCE.
	\end{lemma}
	\begin{proof}
		The polynomial growth of $h$ implies that
		\[
		\sup_{\theta\in\mathcal T_{0,T}} R_\theta
		\le C\left(1+\sup_{0\le \varsigma\le T}|S_\varsigma|^q\right),
		\]
		and, by the moment estimate in Assumption \ref{assum:price}, the right-hand side is bounded in $L^p$ for $p>1$. Hence the reward family is uniformly integrable and is of class $(D)$.
		
		Let $\theta_m\downarrow\theta$. Since $S$ has càdlàg paths,
		$S_{\theta_m}\to S_\theta$ a.s. Hence, by the upper semicontinuity of $h$ and the continuity of the discount factor,
		\[
		\limsup_{m\to\infty}R_{\theta_m}\le R_\theta
		\qquad\text{a.s.}
		\]
		Let now $\theta_m\uparrow\theta$. By the quasi-left continuity of $S$,
		$S_{\theta_m}\to S_\theta$ a.s.; the same upper semicontinuity argument gives the same pointwise inequality. Uniform integrability then yields
		\[
		\limsup_{m\to\infty}\mathbb E[R_{\theta_m}]
		\le \mathbb E[R_\theta]
		\]
		in both cases. Thus the reward family is USCE.
	\end{proof}
	The following results are about the regularity of the stopping value needed for the recursion related to the Snell envelope, which will be defined later. We start first by extending Theorem 3 in  \cite{BassanCeci2002} to polynomial growth rewards, as the results were proven only in the case of bounded reward functions.
	\begin{proposition}\label{prop:bassan-polynomial-extension}
		Let the function $g:\mathbb R^{d}\times[0,M]\times [0,T]\to[0,\infty[$ 
		be upper semicontinuous and of polynomial growth of order $q\geq 1$, namely uniformly with respect to $(z,t)\in [0,M]\times[0,T]$, 
		\[
		0\le g(s,z,t)\le C(1+|s|^q).
		\]
		Define the stopping value
		\[
		u(s,z,t)
		:=
		\sup_{\theta\in\mathcal T_{t,T}}
		\mathbb E_{s,t}
		\left[
		e^{-r(\theta-t)}
		g(S_\theta,z,\theta)
		\right].
		\]
		Then $u$ is upper semicontinuous and satisfies the polynomial growth estimate
		\[
		0\le u(s,z,t)\le C(1+|s|^q).
		\]
	\end{proposition}
	\begin{proof}
		First suppose that $g$ is bounded. Hence Theorem 3 in \cite{BassanCeci2002} for positive bounded upper semicontinuous
		rewards applies and yields that $u$ is upper semicontinuous. The parameter $z$ is regarded as a constant component of the Markov state. Next, we remove the boundedness condition over $g$.
		
		For $N\ge1$, set $g_N(s,z,t):=\min(g(s,z,t),N)$ and let $u_N$ be the stopping value associated with $g_N$.
		Each $g_N$ is bounded,
		non-negative and upper semicontinuous, so the first part gives that $u_N$ is upper
		semicontinuous.
		
		It is clear that $g_N\le g_{N+1}\le g$ and $u_N\le u_{N+1}\le u$. Moreover, for $\varepsilon>0$, choose
		$\theta^\varepsilon\in\mathcal T_{t,T}$ such that
		\[
		u(s,z,t)
		\le
		\mathbb E_{s,t}
		\left[
		e^{-r(\theta^\varepsilon-t)}
		g(S_{\theta^\varepsilon},z,\theta^\varepsilon)
		\right]
		+\varepsilon.
		\]
		Applying monotone convergence to the sequence $(g_N)_{N\geq 1}$, we get
		\[
		\textcolor{black}{\mathbb E_{s,t}}
		\left[
		e^{-r(\theta^\varepsilon-t)}
		g_N(S_{\theta^\varepsilon},z,\theta^\varepsilon)
		\right]
		\uparrow
		\textcolor{black}{\mathbb E_{s,t}}
		\left[
		e^{-r(\theta^\varepsilon-t)}
		g(S_{\theta^\varepsilon},z,\theta^\varepsilon)
		\right],
		\]
		and therefore $\lim_N u_N(s,z,t)\ge u(s,z,t)-\varepsilon$. Letting
		$\varepsilon\downarrow0$ gives $u_N\uparrow u$. 
		
		Now let $(s_m,z_m,t_m)\to(s,z,t)$. Since $g$ has polynomial growth,
		\[
		\begin{aligned}
			0&\le g(S_\theta,z_m,\theta)-g_N(S_\theta,z_m,\theta) \le
			C\bigl(1+|S_\theta|^q\bigr)
			\mathbf 1_{\{C(1+|S_\theta|^q)>N\}}.
		\end{aligned}
		\]
		As the sequence $(s_m)_{m\geq 1}$ converges to $s$, the moment estimate in Assumption \ref{assum:price} gives
		\[
		\sup_m
		\mathbb E_{s_m,t_m}\left[
		\sup_{t_m\le \varsigma\le T}|S_\varsigma|^{pq}
		\right]<\infty.
		\]
		Thus the family
		\[
		\left\{\sup_{t_m\le \varsigma\le T}|S_\varsigma|^q:m\ge1, \,S_{t_m}=s_m\right\}
		\]
		is bounded in $L^p$, and is therefore uniformly integrable. Consequently,
		\[
		\sup_m\sup_{\theta\in\mathcal T_{t_m,T}}
		\mathbb E_{s_m,t_m}
		\left[
		e^{-r(\theta-t_m)}
		\bigl(g(S_\theta,z_m,\theta)-g_N(S_\theta,z_m,\theta)\bigr)
		\right]
		\longrightarrow0
		\]
		as $N\to\infty$. Hence, for every $\varepsilon>0$, one can choose $N$ independent of $m$ such that the last supremum is bounded by $\varepsilon$. Therefore,
		\[
		u(s_m,z_m,t_m)\le u_N(s_m,z_m,t_m)+\varepsilon.
		\]
		Taking the upper limit and using the upper semicontinuity of $u_N$ gives
		\[
		\begin{aligned}
			\limsup_{m\to\infty}u(s_m,z_m,t_m)
			&\le
			\limsup_{m\to\infty}u_N(s_m,z_m,t_m)+\varepsilon \\
			&\le
			u_N(s,z,t)+\varepsilon \\
			&\le
			u(s,z,t)+\varepsilon.
		\end{aligned}
		\]
		Letting $\varepsilon\downarrow0$ proves that $u$ is upper semicontinuous.
		
		Finally, using the growth of $g$,
		\[
		\begin{aligned}
			0\le u(s,z,t)
			&\le
			\sup_{\theta\in\mathcal T_{t,T}}
			\mathbb E_{s,t}
			\left[
			C(1+|S_\theta|^q)
			\right] \\
			&\le
			C
			\mathbb E_{s,t}
			\left[
			1+\sup_{t\le \varsigma\le T}|S_\varsigma|^q
			\right] \\
			&\le
			C(1+|s|^q).
		\end{aligned}
		\]
		This proves the polynomial growth estimate.
	\end{proof}
	Now, we will use the lemma and the proposition above to prove the upper semicontinuity for the stopping value related to our swing option case. 
	\begin{theorem}\label{thm:stopping-value-regularity}
		Let the function $g:\textcolor{black}{\mathbb R^{d}}\times[0,M]\times[0,T]\to[0,\infty[$ be upper semicontinuous and of polynomial growth of order $q$, namely \textcolor{black}{uniformly with respect to} $(z,t)\in [0,M]\times[0,T]$, 
		\[
		0\le g(s,z,t)\le C(1+|s|^q).
		\]
		Define
        \begin{equation}\label{eq:def_w}
        w(s,z,\gamma,t)
		:=
		\sup_{\theta\in\mathcal T_{t+\gamma,T}}
		\mathbb E_{s,t}
		\left[
		e^{-r(\theta-t)}
		g(S_\theta,z,\theta)
		\right],    
        \end{equation}
		with the convention
		\[
		w(s,z,\gamma,t)=0
		\qquad\text{if }t+\gamma>T.
		\]
		Then $w$ is finite, upper semicontinuous in $(s,z,\gamma,t)$, and satisfies
		\[
		0\le w(s,z,\gamma,t)\le C(1+|s|^q).
		\]
		Moreover, for every initial state $(s,z,\gamma,t)$ with $t+\gamma\le T$, the stopping problem admits an optimal stopping time.
	\end{theorem}
	
	\begin{proof}
    Let $u$ be the value associated with $g$:
    \[
    u(s,z,t)
    =
    \sup_{\theta\in\mathcal T_{t,T}}
    \mathbb E_{s,t}
    \left[
    e^{-r(\theta-t)}
    g(S_\theta,z,\theta)
    \right].
    \]
    By Proposition \ref{prop:bassan-polynomial-extension},
    $u$ is upper semicontinuous and satisfies
    \begin{equation}\label{temp_u_bound}
        0\le u(s,z,t)\le C(1+|s|^q).
    \end{equation}

    {\color{black}
    Next, we establish a representation of $w$ in terms
    of $u$. By the conditional Markov representation of
    the stopping value $u$, regarding $z_\sigma$ as a constant
    component of the state after $\sigma$, we have
    \begin{equation}\label{eq:conditional-stopping-value}
        u(S_\sigma,z_\sigma,\sigma)
        =
        \esssup_{\theta\in\mathcal T_{\sigma,T}}
        \mathbb E\left[
        e^{-r(\theta-\sigma)}
        g(S_\theta,z_\sigma,\theta)
        \mid\mathcal F_\sigma
        \right],
    \end{equation}
    for every stopping time $\sigma\leq T$ and every
    $\mathcal F_\sigma$-measurable $z_\sigma\in[0,M]$.

    Set $\alpha=t+\gamma$ and assume that $\alpha\leq T$.
    For $\theta\in\mathcal T_{\alpha,T}$, define
    \[
    G_\theta=
    \mathbb E\left[
    e^{-r(\theta-\alpha)}g(S_\theta,z,\theta)
    \mid\mathcal F_\alpha
    \right].
    \]
    Since the family $(G_\theta)_{\theta\in\mathcal T_{\alpha,T}}$
    is upward directed by pasting stopping times on
    $\mathcal F_\alpha$-measurable events, there exists
    a sequence $(\theta_n)\subset\mathcal T_{\alpha,T}$
    such that
    \[
    G_{\theta_n}\uparrow
    \esssup_{\theta\in\mathcal T_{\alpha,T}}G_\theta
    =u(S_\alpha,z,\alpha)
    \qquad\text{a.s.},
    \]
    where the last equality follows from
    \eqref{eq:conditional-stopping-value}.
    Hence, by the tower property and monotone convergence,
    \[
    \begin{aligned}
        w(s,z,\gamma,t)
        &=
        \sup_{\theta\in\mathcal T_{\alpha,T}}
        \mathbb E_{s,t}
        \left[e^{-r(\alpha-t)}G_\theta\right]\\
        &=
        \lim_{n\to\infty}
        \mathbb E_{s,t}
        \left[e^{-r(\alpha-t)}G_{\theta_n}\right]\\
        &=
        \mathbb E_{s,t}
        \left[e^{-r(\alpha-t)}u(S_\alpha,z,\alpha)\right].
    \end{aligned}
    \]
    Consequently, we obtain the representation}
    \begin{equation}\label{eq:delayed-value-representation}
        w(s,z,\gamma,t)
        =
        \mathbb E_{s,t}
        \left[
        e^{-r(\alpha-t)}u(S_\alpha,z,\alpha)
        \right],
    \end{equation}
    \textcolor{black}{for $\alpha\leq T$, with
    $w(s,z,\gamma,t)=0$ otherwise.}
		
		Let $(s_m,z_m,\gamma_m,t_m)\to(s,z,\gamma,t)$, and set
		$\alpha_m=t_m+\gamma_m$.
		If $\alpha>T$, then $\alpha_m>T$ for all sufficiently large $m$, so
		$w(s_m,z_m,\gamma_m,t_m)=0$ eventually and upper semicontinuity is immediate. Therefore, we assume $\alpha\le T$ and it is enough to consider $\alpha_m\leq T$. 
		The equality \eqref{eq:delayed-value-representation} gives
		\[
		w(s_m,z_m,\gamma_m,t_m)
		=
		\mathbb E_{s_m,t_m}
		\left[
		e^{-r(\alpha_m-t_m)}
		u(S_{\alpha_m},z_m,\alpha_m)
		\right].
		\]
		By the assumptions on the \textcolor{black}{market state process}, as
		$(s_m,\alpha_m,z_m,t_m)\to(s,\alpha,z,t)$,
		\[
		(S_{\alpha_m}^{t_m,s_m},z_m,\alpha_m)
		\to
		(S_{\alpha}^{t,s},z,\alpha),
		\]
		in the weak sense, where $S^{t_m,s_m}$ means that the process $S$ has the initial state $S_{t_m}=s_m$. Moreover, since $(s_m)_{m\geq1}$ converges to $s$ and $u$ has a polynomial growth of order $q$,
		\[
		\sup_m
		\mathbb E_{s_m,t_m}\left[
		\left(e^{-r(\alpha_m-t_m)}
		u(S_{\alpha_m},z_m,\alpha_m)\right)^p
		\right]<\infty.
		\]
		The sequence is therefore uniformly integrable. Since $u$ is upper semicontinuous, by the Portmanteau theorem, we obtain
		\[
		\begin{aligned}
			\limsup_{m\to\infty}w(s_m,z_m,\gamma_m,t_m)
			&\le
			\mathbb E_{s,t}
			\left[
			e^{-r(\alpha-t)}
			u(S_\alpha,z,\alpha)
			\right] \\
			&=
			\textcolor{black}{w(s,z,\gamma,t)}.
		\end{aligned}
		\]
		Thus $w$ is upper semicontinuous. Noting that $\mathcal T_{t+\gamma,T}\subseteq \mathcal T_{t,T}$ and using the polynomial growth estimate \eqref{temp_u_bound} yield
		\[
		0\le w(s,z,\gamma,t)\leq u(s,z,t)\le C(1+|s|^q).
		\]
		Finally, fix $(s,z,\gamma,t)$ with $t+\gamma\le T$ and set
		\[
		R_\theta:=e^{-r(\theta-t)}g(S_\theta,z,\theta),
		\qquad
		\theta\in\mathcal T_{t+\gamma,T}.
		\]
		The polynomial growth condition and the moment estimate imply that
		$(R_\theta)_{\theta\in\mathcal T_{t+\gamma,T}}$ is of class $(D)$. Moreover, applying Lemma \ref{lem:usce-from-qlc} to $g$ shows that the reward family is USCE. By Theorem \ref{thm:snell-mertens}, the supremum is
		attained.
		
	\end{proof}
	\begin{remark}
		In the proof of Theorem \ref{thm:stopping-value-regularity}, the key idea is to reformulate $w(s,z,\gamma,t)$ as in \eqref{eq:delayed-value-representation}. More precisely, the following equalities hold
		\[
		w(s,z,\gamma,t)
		=
		\sup_{\theta\in\mathcal T_{t+\gamma,T}}
		\mathbb E_{s,t}
		\left[
		e^{-r(\theta-t)}
		g(S_\theta,z,\theta)
		\right]= \mathbb E_{s,t}
		\left[
		e^{-r(\alpha-t)}
		u(S_\alpha,z,\alpha)
		\right],
		\]
		where $u(s,z,t)
		=
		\sup_{\theta\in\mathcal T_{t,T}}
		\mathbb E_{s,t}
		\left[
		e^{-r(\theta-t)}
		g(S_\theta,z,\theta)
		\right]$ and $\alpha = t+\gamma$. The first equality identifies $w(s,z,\gamma,t)$ as the value of an optimal stopping problem subject to the constraint that stopping is not permitted before the waiting period has elapsed. The second equality is a consequence of its dynamic programming representation. Over the interval $[t,\alpha[$, the state process evolves without any stopping decision being available. At time $\alpha$, the constraint is lifted, and $u(S_\alpha,z,\alpha)$ gives the value of the subsequent unconstrained optimal stopping problem, conditional on the state $S_\alpha$.
	\end{remark}
	The methodology to prove the existence of an optimal exercise strategy is based on reducing the swing option to a sequence of ordinary stopping problems. At level
	$i$, the reward process $G^{(i)}$ represents the value of exercising once immediately and
	then continuing optimally with at most $i-1$ further exercises. The choice of
	when to take this reward is then an optimal stopping problem.
	
	We now define a sequence of stopping problems. The index $i$ denotes the maximal
	number of exercises still available in the induction. The value of the original
	contract is obtained at level $i=n$, given by \eqref{eq:n-bound}.
	
	Set inductively the sequence of the optimal stopping time problem as
	\begin{equation}\label{eq:V-recursive}
		V^{(0)}:=0 \quad \text{and } \quad
		V_t^{(i)}(z,\gamma)
		:=
		\operatorname*{ess\,sup}_{\theta\in\mathcal T_{t+\gamma,T}}
		\mathbb E
		\left[
		e^{-r(\theta-t)}
		G_\theta^{(i)}(z)
		\,\middle|\,\mathcal F_t
		\right],\, i=1,2,\cdots,n,
	\end{equation}
	with the convention \(V_t^{(i)}(z,\gamma)=0\) if \(t+\gamma>T\) and where the $i$-th exercise reward process $G^{(i)}(z)$ is defined by
	\begin{equation}\label{eq:exercise-reward}
		G_t^{(i)}(z)
		:=	\left(
		\sup_{a\in A(z)}
		\left\{
		H(S_t,a)+V_t^{(i-1)}(z+a,\tau(a))
		\right\}
		\right)^+,    
	\end{equation}
	with the convention $G_t^{(i)}(z)=0$ for $A(z)=\emptyset$, and $(\cdot)^+$ is employed to assure that the reward $G^{(i)}$ stays positive. In particular, if every admissible exercise decision $a\in A(z)$ yields a negative reward, the value is set to zero, corresponding to the non exercise decision $a=0$.
	The Snell envelope methodology for multiple stopping problems in the swing option setting has
	been studied in \cite{CarmonaTouzi2008} and \cite{BenLatifa04072015}. The latter work is particularly
	close to our framework, as it allows for Lévy driven price dynamics. In contrast, our contribution extends this line of analysis by enriching each Snell envelope recursion with an embedded
	optimisation over the exercise quantity, subject to contractual constraints, and by incorporating a
	volume dependent waiting time between successive exercises. The previous works apply the Snell envelope formulated in \cite{Karoui1981LesAP}, however, in our case, we use the one studied by \cite{KobylanskiQuenez2012} where we can allow for weaker assumptions over the price process and the reward function.
	

    To this end, we first establish some useful properties of the processes $V^{(i)}(z,\gamma)$ \eqref{eq:V-recursive} and $G^{(i)}(z)$ \eqref{eq:exercise-reward}.
	
	\begin{lemma}
		\label{lem:moment-estimates}
		For every $i=0,1,\ldots,n$, every $z\in[0,M]$,
		and every $\gamma\ge0$,
		\[
		0\le V_t^{(i)}(z,\gamma)
		\le
		(M-z)\mathbb E[\bar H\mid\mathcal F_t],
		\qquad 0\le t\le T.
		\]
		where, for $q\geq 1$,  $\bar H=C\left(1+\sup_{0\le t\le T}|S_t|^q\right)$. Moreover, for every $i=1,2,\ldots,n$, and every $z\in [0,M]$, 
		\[
		0\le G_t^{(i)}(z)
		\le
		(M-z)\mathbb E[\bar H\mid\mathcal F_t],
		\qquad 0\le t\le T.
		\]
		Consequently, for \textcolor{black}{$p$ as in Assumption \ref{assum:price}}, 
		\[
		\mathbb E
		\left[
		\sup_{0\le t\le T}|V_t^{(i)}(z,\gamma)|^p
		\right]<\infty \quad \text{and}\quad 
        \mathbb E
		\left[
		\sup_{0\le t\le T}|G_t^{(i)}(z)|^p
		\right]<\infty.
		\]
		In particular, the processes $V^{(i)}(z,\gamma)$
		and $G^{(i)}(z)$ are of class $(D)$.
	\end{lemma}
	
\begin{proof}
		The proof is by induction. For $i=0$, the result is immediate.
		
		Assume the estimate holds for $V^{(i-1)}$, $i\geq 1$.
		If $A(z)=\varnothing$, then $G_t^{(i)}(z)=0$.
		Otherwise, let $a\in A(z)$. Since $a\ge\underline L>0$,
		Assumption \ref{assum:payoff} implies, for $t\in [0,T]$,
		\[
		H(S_t,a)\le |H(S_t,a)|
		\le C(1+|S_t|^q)
		\le a\,\mathbb E[\bar H\mid\mathcal F_t].
		\]
		where  $\bar H=C\left(1+\sup_{0\le t\le T}|S_t|^q\right)$. By the induction hypothesis, on $\{t+\tau(a)\le T\}$,
		\[
		V_{t+\tau(a)}^{(i-1)}(z+a,0)
		\le
		(M-z-a)\mathbb E[\bar H\mid\mathcal F_{t+\tau(a)}].
		\]
		Therefore, using $e^{-r\tau(a)}\le1$ and the tower property,
		\[
		\begin{aligned}
			&\mathbb E
			\left[
			\mathbf 1_{\{t+\tau(a)\le T\}}
			e^{-r\tau(a)}
			V_{t+\tau(a)}^{(i-1)}(z+a,0)
			\,\middle|\,\mathcal F_t
			\right]\le
			(M-z-a)\mathbb E[\bar H\mid\mathcal F_t].
		\end{aligned}
		\]
		It follows that
		\[
		H(S_t,a)+
		\mathbb E
		\left[
		\mathbf 1_{\{t+\tau(a)\le T\}}
		e^{-r\tau(a)}
		V_{t+\tau(a)}^{(i-1)}(z+a,0)
		\,\middle|\,\mathcal F_t
		\right]
		\le
		(M-z)\mathbb E[\bar H\mid\mathcal F_t].
		\]
		Noting that $ V^{(i-1)}_t(z+a,\tau(a)) = \mathbb E
		\left[
		\mathbf 1_{\{t+\tau(a)\le T\}}
		e^{-r\tau(a)}
		V_{t+\tau(a)}^{(i-1)}(z+a,0)
		\,\middle|\,\mathcal F_t
		\right]$, and 
		taking the supremum over $a\in A(z)$ and then its positive part gives by means of \eqref{eq:exercise-reward}
		\[
		0\leq G_t^{(i)}(z)
		\le
		(M-z)\mathbb E[\bar H\mid\mathcal F_t].
		\]
		Using \eqref{eq:V-recursive} and the tower property,
		\[
		\begin{aligned}
			V_t^{(i)}(z,\gamma)
			&\le
			\operatorname*{ess\,sup}_{\theta\in\mathcal T_{t+\gamma,T}}
			\mathbb E
			\left[
			e^{-r(\theta-t)}
			(M-z)\mathbb E[\bar H\mid\mathcal F_\theta]
			\,\middle|\,\mathcal F_t
			\right] \\
			&\le
			(M-z)\mathbb E[\bar H\mid\mathcal F_t].
		\end{aligned}
		\]
		The non-negativity of $V^{(i)}$ follows from the
		non-negativity of $G^{(i)}$. Finally,
		\[
		\sup_{0\le t\le T}V_t^{(i)}(z,\gamma)
		\le
		M\sup_{0\le t\le T}\mathbb E[\bar H\mid\mathcal F_t],
		\]
		and the same estimate holds for $G^{(i)}$.
		By Doob's maximal inequality,
		\[
		\mathbb E
		\left[
		\sup_{0\le t\le T}
		\left(\mathbb E[\bar H\mid\mathcal F_t]\right)^p
		\right]
		\le
		\left(\frac{p}{p-1}\right)^p
		\mathbb E[\bar H^p]
		<\infty.
		\]
		Thus, the $L^p$ estimates hold. Since $p>1$,
		the associated families are uniformly integrable,
		so the processes are of class $(D)$.
	\end{proof}
	
	Now, we move to the study of the attainability and measurability of the supremum in the definition of the exercise reward \eqref{eq:exercise-reward}, which is an important step in order to prove later the existence of an optimal exercise strategy.
	
	\begin{theorem}
		\label{thm:recursive-reward-regularity}
		For every $i=1,2,\ldots,n$, the following holds.
		\begin{itemize}
			\item[(i)] For
			every $z\in[0,M]$ with $A(z)\neq\varnothing$, the supremum over $A(z)$ in \eqref{eq:exercise-reward} is attained. Moreover, there exists an $\mathcal F_t$-measurable $a_t^{*,i}(z):=\widehat a_i(S_t,z,t)$, such that 
			\[
			\begin{aligned}
				&\sup_{a\in A(z)}
				\left\{
				H(S_t,a)+
				\mathbb E
				\left[
				\mathbf 1_{\{t+\tau(a)\le T\}}
				e^{-r\tau(a)}
				V_{t+\tau(a)}^{(i-1)}(z+a,0)
				\,\middle|\,\mathcal F_t
				\right]
				\right\} \\
				&\quad=
				H(S_t,a_t^{*,i}(z))+
				\mathbb E
				\left[
				\mathbf 1_{\{t+\tau(a_t^{*,i}(z))\le T\}}
				e^{-r\tau(a_t^{*,i}(z))}
				V_{t+\tau(a_t^{*,i}(z))}^{(i-1)}
				(z+a_t^{*,i}(z),0)
				\,\middle|\,\mathcal F_t
				\right].
			\end{aligned}
			\]
			\item[(ii)]  The value process \eqref{eq:V-recursive} can be formulated as 
			\[
			V_t^{(i)}(z,\gamma)=w_i(S_t,z,\gamma,t),
			\]
			where $w_i$ is non-negative, upper semicontinuous and of polynomial growth.
		\end{itemize}
	\end{theorem}
	\begin{proof}
    We proceed by induction on $i$. For $i=0$,
    $V^{(0)}\equiv 0$, so $w_0\equiv 0$ is non-negative,
    continuous, and of polynomial growth.

    Assume now that the result has been proved up to level $i-1$.
    Thus, $V_t^{(i-1)}(z,\gamma)=w_{i-1}(S_t,z,\gamma,t)$,
    where $w_{i-1}$ is non-negative, upper semicontinuous,
    and of polynomial growth. Suppose that $A(z)\neq\varnothing$,
    and, for $a\in A(z)$, define 
    \[ 
    \Psi_i(\textcolor{black}{s,z,a,t})
    :=
    H(s,a)
    +\mathbf 1_{\{t+\tau(a)\leq T\}}
    \mathbb E_{s,t}
    \left[
    e^{-r\tau(a)}
    w_{i-1}\bigl(S_{t+\tau(a)},z+a,0,t+\tau(a)\bigr)
    \right].
    \]

    We show that $\Psi_i$ is upper semicontinuous. Let 
    \[
    D=\{(a,t):t+\tau(a)\leq T\}.
    \]
    Since $\tau$ is continuous, $D$ is closed.
    Let 
    \[ 
    (s_m,z_m,a_m,t_m)\longrightarrow(s,z,a,t),
    \qquad a_m\in A(z_m),\quad a\in A(z).
    \] 
    By the continuity of $\tau$,
    $\tau(a_m)\longrightarrow\tau(a)$.
    When $t_m+\tau(a_m)>T$, the continuation term in
    $\Psi_i$ is zero.
    {\color{black}
    If $t+\tau(a)>T$, this holds for all sufficiently large $m$.
    We therefore assume that $t+\tau(a)\leq T$ and consider
    the indices for which $t_m+\tau(a_m)\leq T$.
    }
    Then, we have
    \[ 
    \bigl(S_{t_m+\tau(a_m)}^{t_m,s_m},
    z_m+a_m,0,t_m+\tau(a_m)\bigr)
    \longrightarrow
    \bigl(S_{t+\tau(a)}^{t,s},z+a,0,t+\tau(a)\bigr)
    \]
    in the weak sense, where we recall that
    $S^{t_m,s_m}$ means $S_{t_m}=s_m$.
    Since $w_{i-1}$ is upper semicontinuous and of polynomial
    growth, and since the moment estimate implies uniform
    integrability along the convergent sequence $(s_m)$,
    the Portmanteau theorem
    yields
    \[
    \begin{aligned}
    \limsup_{m\to\infty}\,
    &\mathbb E_{s_m,t_m}
    \left[
    e^{-r\tau(a_m)}
    w_{i-1}\bigl(S_{t_m+\tau(a_m)},z_m+a_m,0,
    t_m+\tau(a_m)\bigr)
    \right]\\
    &\leq
    \mathbb E_{s,t}
    \left[
    e^{-r\tau(a)}
    w_{i-1}\bigl(S_{t+\tau(a)},z+a,0,t+\tau(a)\bigr)
    \right].
    \end{aligned}
    \]
    Multiplying by the  non-negative upper semicontinuous indicator $\mathbf 1_D$ in the inequality above yields the upper semicontinuity of the continuation term.
    Since $H$ is upper semicontinuous by Assumption
    \ref{assum:payoff}, it follows that $\Psi_i$ is upper
    semicontinuous.

    On the set $D_A=\{z\in[0,M]:A(z)\neq\varnothing\}$,
    the correspondence $z\mapsto A(z)$ is compact-valued
    and continuous.
    {\color{black}
    Hence, by the upper semicontinuity of $\Psi_i$, the
    supremum over $A(z)$ is attained. Define
    \[
    \widehat a_i(s,z,t):=
    \min\operatorname*{arg\,max}_{a\in A(z)}
    \Psi_i(s,z,a,t).
    \]
    For every $c\in\mathbb R$, we have
    \[
    \{\widehat a_i\leq c\}
    =
    \left\{
    \sup_{\substack{a\in A(z)\\a\leq c}}\Psi_i(s,z,a,t)
    =
    \sup_{a\in A(z)}\Psi_i(s,z,a,t)
    \right\},
    \]
    with the convention $\sup\varnothing=-\infty$.
    Both supremum functions are upper semicontinuous
    by compactness of the common action interval and
    the closed-graph property of the corresponding sets
    of admissible amounts. Hence, $\widehat a_i$ is Borel
    measurable.

    By the induction hypothesis and the strong Markov
    property, the continuation term in $\Psi_i$ agrees
    with the conditional expectation in $(i)$.}
    This proves $(i)$. In particular, we may set
    $a_t^{*,i}(z):=\widehat a_i(S_t,z,t)$.
    Thus, $G^{(i)}$ can be written as 
    \[ 
    G_t^{(i)}(z)
    =
    \left(\sup_{a\in A(z)}\Psi_i(S_t,z,a,t)\right)^+
    =
    \left(\Psi_i\bigl(S_t,z,a_t^{*,i}(z),t\bigr)\right)^+.
    \] 
    By the upper semicontinuity of $\Psi_i$, together with
    the continuity and compactness properties of $A$ on $D_A$,
    \textcolor{black}{it follows that the function}
    \[ 
    (s,z,t)\longmapsto\sup_{a\in A(z)}\Psi_i(s,z,a,t)
    \] 
    is upper semicontinuous, see Lemma 17.30 in  \cite{AliprantisBorder2006}.
    Since the function $x\mapsto x^+$ is continuous and
    nondecreasing, it follows that
    {\color{black}
    \[
    g_i(s,z,t):=
    \left(\sup_{a\in A(z)}\Psi_i(s,z,a,t)\right)^+
    \]
    is non-negative and upper semicontinuous on $D_A$.
    Moreover, by Assumption \ref{assum:payoff} and the
    induction hypothesis, $g_i$ has polynomial growth
    of order $q$.

    As $G_t^{(i)}(z)=g_i(S_t,z,t)$,
    }
    Lemma \ref{lem:usce-from-qlc} then yields the USCE
    property of the discounted reward family
    $\bigl(e^{-r\theta}G_\theta^{(i)}(z)\bigr)_
    {\theta\in\mathcal T_{0,T}}$. 

    Finally, Theorem \ref{thm:stopping-value-regularity},
    applied to \textcolor{black}{$g_i$}, gives, 
    \textcolor{black}{using the conditional Markov
    representation,}
    \[ 
    V_t^{(i)}(z,\gamma)=w_i(S_t,z,\gamma,t), 
    \] 
    where $w_i$ is non-negative, upper semicontinuous,
    and of polynomial growth.
    This proves $(ii)$ and completes the induction. 
\end{proof}
	The following lemma will be used in the recursion applied in the proof of Theorem \ref{thm:exact-optimal-strategy}.
	\begin{lemma}
		\label{prop:optimal-stopping-step}
{\color{black}
Fix $i=1,2,\ldots,n$. Let $\sigma\leq T$ be a stopping time and $(z_\sigma,\gamma_\sigma)$ an $\mathcal F_\sigma$-measurable pair taking values in $[0,M]\times[0,\infty)$. Set $\alpha=(\sigma+\gamma_\sigma)\wedge T$ and $B_\sigma=\{\sigma+\gamma_\sigma\leq T\}$. Then the stopping problem
\[
\begin{aligned}
V_\sigma^{(i)}(z_\sigma,\gamma_\sigma)&:=w_i(S_\sigma,z_\sigma,\gamma_\sigma,\sigma)\\
&=\esssup_{\theta\in\mathcal T_{\alpha,T}}\mathbb E\left[\mathbf1_{B_\sigma}e^{-r(\theta-\sigma)}g_i(S_\theta,z_\sigma,\theta)\mid\mathcal F_\sigma\right]
\end{aligned}
\]
admits an optimal stopping time.
}
	\end{lemma}
\begin{proof}
{\color{black}
    Since $\gamma_\sigma$ is $\mathcal F_\sigma$-measurable,
    $\alpha$ is a stopping time and $B_\sigma\in\mathcal F_\sigma$.
    By the conditional Markov representation, the strong Markov
    property and \eqref{eq:def_w},
    the stated equality holds.

    By the same argument as in Lemma \ref{lem:usce-from-qlc},
    the discounted reward process
    $(\mathbf 1_{B_\sigma}e^{-r\varsigma}g_i(S_\varsigma,z_\sigma,\varsigma))_\varsigma$ is non-negative,
    of class $(D)$ and USCE. Hence, by Theorem
    \ref{thm:snell-mertens} applied at $\alpha$ and the
    tower property, the stopping problem admits an
    optimal stopping time.
}
\end{proof}
	Define by $\mathcal{A}_i$ the set of admissible strategies with at most $i$ remaining exercise decisions, i.e. $\mathcal{A}_i(z,\gamma,t) = \{\pi \in \mathcal{A}(z,\gamma,t): m(\pi)\leq i\}$.
	\begin{theorem}
		\label{thm:exact-optimal-strategy}
		For every initial state $(z,\gamma,t)$, there exists an
		admissible strategy
		\[
		\pi^*
		=
		((\theta_k^*,a_k^*))_{k=1}^{m^*}
		\in
		\mathcal A_n(z,\gamma,t)
		\]
		such that, for $\hat J_t$ in \eqref{eq:J},
		\[
		V_t^{(n)}(z,\gamma)
		=
		\operatorname*{ess\,sup}_{\pi\in\mathcal A_n(z,\gamma,t)}
		\hat J_t(\pi;z,\gamma)
		=
		\hat J_t(\pi^*;z,\gamma).
		\]
		Since every admissible strategy for the original contract has at most $n$ positive exercises, according to formula \eqref{eq:n-bound}, $V^{(n)}$ is the value of the swing option contract.
	\end{theorem}
	\begin{proof}
		{\color{black}
We proceed by induction on the maximal number of remaining
positive exercises, allowing the initial time $t$ to be a
stopping time bounded by $T$ and $(z,\gamma)$ to be an
$\mathcal F_t$-measurable pair. In this setting, the admissibility
constraints hold almost surely and we use the representation
$V_t^{(i)}(z,\gamma)=w_i(S_t,z,\gamma,t)$.
}
		
		For $i=0$, no positive exercise can be made and $V^{(0)}\equiv0$, so the result is
		immediate.
		
		Assume the result holds for $i-1$ and fix $(z,\gamma,t)$. Let
		\[
		\pi=((\theta_k,a_k))_{k=1}^{m(\pi)}
		\in \mathcal A_i(z,\gamma,t)
		\]
{\color{black}
be arbitrary. Set $\rho=\theta_1\wedge T$ and $B_1=\{\theta_1\leq T\}\in\mathcal F_\rho$, with $\theta_1=+\infty$ if no exercise is made. On $B_1$, let $a_1\in A(z)$ be the first exercise amount. After this exercise, the continuation strategy is admissible for the problem with at most $i-1$ remaining exercises, cumulative volume $z+a_1$, and remaining waiting time $\tau(a_1)$. On $B_1^c$ the reward is zero. We may apply the induction hypothesis at $\rho$ to the random continuation state. Hence,
}
{\color{black}
\[
\begin{aligned}
\hat J_t(\pi;z,\gamma)
&\leq \mathbb E\left[\mathbf1_{B_1}e^{-r(\rho-t)}
\left(H(S_\rho,a_1)+V_\rho^{(i-1)}(z+a_1,\tau(a_1))\right)\mid\mathcal F_t\right]\\
&\leq\mathbb E\left[\mathbf1_{\{t+\gamma\leq T\}}e^{-r(\rho-t)}G_\rho^{(i)}(z)\mid\mathcal F_t\right]\\
&\leq V_t^{(i)}(z,\gamma).
\end{aligned}
\]
The last inequality follows from Lemma \ref{prop:optimal-stopping-step}, since $\rho\geq(t+\gamma)\wedge T$.
}
		Taking the essential supremum over all admissible strategies gives
		\[
		\operatorname*{ess\,sup}_{\pi\in\mathcal A_i(z,\gamma,t)}
		\hat J_t(\pi;z,\gamma)
		\le
		V_t^{(i)}(z,\gamma).
		\]
		
		Conversely, by Lemma \ref{prop:optimal-stopping-step}, choose an optimal stopping
		time \textcolor{black}{$\theta^{*,i}\in\mathcal T_{(t+\gamma)\wedge T,T}$} for the stopping problem defining $V_t^{(i)}(z,\gamma)$.
		
		On the event \textcolor{black}{$B:=\{t+\gamma\leq T\}\cap\{G_{\theta^{*,i}}^{(i)}(z)>0\}$},
		Theorem \ref{thm:recursive-reward-regularity} gives an optimal exercise volume $a^{*,i}:=\textcolor{black}{\widehat a_i(S_{\theta^{*,i}},z,\theta^{*,i})}\in A(z)$, such that
		\[
		\begin{aligned}
			G_{\theta^{*,i}}^{(i)}(z)
			&=
			H(S_{\theta^{*,i}},a^{*,i}) +
			V_{\theta^{*,i}}^{(i-1)}\bigl(z+a^{*,i},\tau(a^{*,i})\bigr)
		\end{aligned}
		\]
		on $B$. On $B^c$, no exercise is made.
		
		By the induction hypothesis, on $B$ there exists an optimal continuation strategy for $V_{\theta^{*,i}}^{(i-1)}\bigl(z+a^{*,i},\tau(a^{*,i})\bigr)$,
		with the convention that the continuation value is zero if
		$\theta^{*,i}+\tau(a^{*,i})>T$. Pasting the first optimal stopping time, and the optimal volume
		on $B$, then the optimal continuation strategy yields an admissible strategy in
		$\mathcal A_i(z,\gamma,t)$. On $B^c$, the strategy simply makes no further exercise.
{\color{black}
The pasting is admissible since $B\in\mathcal F_{\theta^{*,i}}$, and the induction hypothesis applies also to the random continuation state.
}
		
		The optimal stopping identity, the definition of $G^{(i)}$, the induction hypothesis and
		the tower property show that this pasted strategy attains $V_t^{(i)}(z,\gamma)$. Therefore
		\[
		V_t^{(i)}(z,\gamma)
		\le
		\operatorname*{ess\,sup}_{\pi\in\mathcal A_i(z,\gamma,t)}
		\hat J_t(\pi;z,\gamma).
		\]
		Combining both inequalities proves the statement at level $i$. Taking $i=n$ completes the
		proof.
	\end{proof}

	\section{Swing option value}
	\subsection{Electricity price model}
	\textcolor{black}{    
Henceforth, we consider the Markov state process
\begin{equation}\label{eq:pricemodel}
    S = (X, Y),
\end{equation}
where the electricity spot price is modelled by $X+Y$, similarly to \cite{reSwing}. Here, $X$ represents the diffusion component of prices and $Y$ captures temporary spike effects.}

	The component $X$ is modelled as an Ornstein--Uhlenbeck diffusion, 
	\[
	dX_t=\alpha(\mu(t)-X_t)\,dt+\sigma\,dW_t,\, \text{ for } t\in [0,T],
	\]
	which enforces reversion toward the long run mean level $\mu(t)$ at speed $\alpha>0$ and accounts for the continuous fluctuations of the spot price. $\mu$ is \textcolor{black}{a bounded Lipschitz continuous deterministic function} of time reflecting the seasonality of prices.
	
	Spikes are introduced through a mean reverting jump component,
	\[
	dY_t=-\beta Y_t\,dt+J_t\,dN_{\lambda,t},\, \text{ for } t\in [0,T],
	\]
	where $N_{\lambda}$ is a Poisson process with intensity $\lambda$ and $J_t$ denotes the jump sizes. The parameter $\beta$ controls the speed at which spike effects decay after occurrence and is usually larger than $\alpha$, reflecting the short-lived nature of spikes. In this paper, we consider only jumps with finite activity.
{\color{black}
We assume that the Brownian motion, the Poisson process and the sequence of i.i.d.\ jump sizes are mutually independent, and that the jump sizes satisfy the moment condition \eqref{assum:moment} below.
}
	
	This linear model is particularly convenient in electricity markets because spot prices may become very small or even negative; as it avoids imposing positivity. We recall the option value taking into account the described price process:
	\begin{equation}\label{eq:value}
		v(x,y,z,\gamma,t)= \sup_{\pi\in \mathcal{A}(z,\gamma,t)}\mathbb{E}_{x,y,z,\gamma,t}\left[
		\sum_{k=1}^{m(\pi)}e^{-r(\theta_k-t)}a_{k}(X_{\theta_k}+Y_{\theta_k}-K)\right],
	\end{equation}
{\color{black}
where we consider the payoff $H((x,y),a)=a(x+y-K)$ with $K$ the option strike. The results of the previous sections apply by taking $(X,Y)$ as the Markov state process. Assumptions \ref{assum:price} and \ref{assum:payoff} hold, in particular with $q=1$ and, for $p>1$, $t\in[0,T]$ and $a\in[\underline L,\overline L]$,
}
\begin{equation}\label{assum:linear}
     \mathbb E_{x,y,t}
	\left[
	\sup_{t\le \varsigma\le T}\textcolor{black}{(|X_\varsigma|+|Y_\varsigma|)^p}
	\right]
	\le C(1+|x|^{p}+|y|^{p}) \quad \text{and}\quad
	\textcolor{black}{|H((x,y),a)|}\leq C(1+|x|+|y|).
\end{equation}
{\color{black}
Theorems \ref{thm:recursive-reward-regularity} and \ref{thm:exact-optimal-strategy} imply that $v$ is jointly upper semicontinuous.
}
	\subsection{Viscosity characterisation}
	\label{subsec:viscosity-characterization}
	In this section, we aim to characterise the value function \eqref{eq:value} as a \textcolor{black}{viscosity solution} of the associated PIDE--QVI: 
	\begin{equation}
		\label{PIDE-QVI}
		\begin{cases}
			-\partial_t v-\mathcal Lv+\partial_\gamma v=0,
			& \gamma>0,\\[0.4em]
			\displaystyle
			\min\left(
			-\partial_t v-\mathcal Lv,
			\ v-\mathcal Mv
			\right)=0,
			& \gamma=0.
		\end{cases}
	\end{equation}
	where $\mathcal L$ is an operator applied to $v$ such that \[
	\begin{aligned}
		(\mathcal Lv)(x,y,z,\gamma,t)
		:={}&
		\frac{\sigma^2}{2}\partial_{xx}v(x,y,z,\gamma,t)
		+\alpha\bigl(\mu(t)-x\bigr)\partial_xv(x,y,z,\gamma,t)
		-\beta y\partial_yv(x,y,z,\gamma,t)\\
		&-rv(x,y,z,\gamma,t)
		+\lambda\int_{\mathbb R}
		\bigl[
		v(x,y+\xi,z,\gamma,t)-v(x,y,z,\gamma,t)
		\bigr]f(\xi)\,d\xi,
	\end{aligned}
	\]
	and the exercise operator $\M$ writes
	\[
	(\mathcal Mv)(x,y,z,0,t)
	:=
	\sup_{a\in A(z)}
	\left\{
	a (x+y-K)
	+v(x,y,z+a,\tau(a),t)
	\right\},
	\]
	where $f$ is the density function of the jump size $J$, $\lambda$ the jump intensity and $\tau$ the waiting time function.
{\color{black}
We use the convention $\mathcal Mv=-\infty$ whenever $A(z)=\varnothing$.
}
	Moreover, the boundary and terminal conditions read
	\begin{equation}\label{BTC}
		\begin{split}
			\textcolor{black}{v(x,y,z,\gamma,t)}&=0\qquad\textcolor{black}{\text{for }M-z<\underline L},\\
			v(x,y,z,\gamma,t)&=0 \qquad \text{for } t+\gamma>T,\\
			\textcolor{black}{v(x,y,z,\gamma,t)}&=\textcolor{black}{e^{-r\gamma}\varphi(z)\mathbb E_{x,y,t}[(X_T+Y_T-K)^+],\quad t+\gamma=T.}
		\end{split}
	\end{equation}
	with 
	\begin{equation}\label{eq:phi}
		\varphi(z)
		=
		\begin{cases}
			\min(\overline{L},M-z), & M-z\geq\underline L,\\
			0, & M-z<\underline L.
		\end{cases}
	\end{equation}
	\begin{remark}
	    The payoff function considered in the value function \eqref{eq:value} is a simple case of the payoff functions covered by Assumption \ref{assum:payoff}. Although its particular form allows for some simplifications, we retain more general arguments that do not rely on its linear structure. In particular, the Theorems \ref{thm:value-viscosity}, \ref{thm:comparison-pide-qvi} and \ref{cor:uniqueness-pide-qvi} extend, with minor adaptations to the growth and moment conditions, to the general class of payoffs satisfying Assumption \ref{assum:payoff}. Additional regularity may be required for the uniqueness result, especially when discontinuities of the payoff lead to different upper and lower semicontinuous envelopes of the terminal reward, or when the spatial translation used in the uniqueness proof does not preserve the exercise payoff inequality, see the proof of Theorem \ref{cor:uniqueness-pide-qvi}.
	\end{remark}
	Viscosity solutions provide the standard weak notion of solutions to nonlinear
	partial differential equations that are not expected to be smooth which is the case in this paper;
	see \cite{UserGuide}. Comparison machinery for equations with non-local terms has been developed in \cite{JakobsenKarlsen2005,JakobsenKarlsen2006} and \cite{BarlesImbert2008}. {\color{black}
In the context of optimal stopping, \cite{Pham1998}
characterises the value function of a finite horizon
optimal stopping problem for controlled jump diffusions
as the unique viscosity solution of the associated
integro-differential variational inequality.
}Moreover, in	\cite{BiswasJakobsenKarlsen2010}, the authors prove, by dynamic programming, that the value
	functions of optimal switching and control problems driven by jump diffusions are
	viscosity solutions of systems of PIDEs, while \cite{Seydel2009}
	establishes general existence and comparison results for
	HJB--QVIs with jumps. In the swing option literature, 
	\cite{ShaoXiangSong2018} obtain a viscosity characterisation for a multiple stopping
	model with a constant refraction period and local volume constraints under regime switching with a mean reverting diffusion price model. The viscosity solution has also been studied in \cite{BenLatifa04072015} for a sequence of HJBVIs to characterise the value function of swing options under a Lévy price process.
	
	The present problem differs from these formulations in the sense that we do not use a sequence of PIDEs or QVIs as in the work of \cite{Dahlgren2005,BenLatifa04072015,ShaoXiangSong2018, Kjaer,reSwing}. But, we model the option value as the solution of a coupled PIDE--QVI since we have taken the remaining waiting time as a state variable to characterise the switching between a PIDE and QVI problem. 
	
	
	Define, for convenience, the sets 
	
	\[
	\begin{aligned}
		\mathcal D
		&:={}
		\left\{
		(x,y,z,\gamma,t)\in
		\mathbb R^2\times[0,M]\times[0,\tau(\overline L)]\times[0,T]:
		t+\gamma\leq T
		\right\},\\
		\mathcal D_+
		&:={}
		\mathcal D\cap\{\gamma>0\},
		\qquad
		\mathcal D_0
		:={}
		\mathcal D\cap\{\gamma=0\},
	\end{aligned}
	\]
	where $	\mathcal D_+$ corresponds to the waiting region and $	\mathcal D_0$ to the exercise region for the option holder.
{\color{black}
Define also the sets
\[
\partial_T:=\mathcal D\cap\{t+\gamma=T\}\quad\text{and}\quad
\partial_M:=\mathcal D\cap\{M-z<\underline L\}.
\]
Unless otherwise specified, functions are extended by zero whenever $t+\gamma>T$.
}
	For a function $u$, define the semicontinuous envelopes, for a fixed $z\in [0,M]$,
	\[
	\begin{aligned}
		u^*(x,y,z,\gamma,t)
		&:={}
		\limsup_{\substack{
				(x',y',\gamma',t')\to(x,y,\gamma,t)\\
				t'+\gamma'\leq T
		}}
		u(x',y',z,\gamma',t'),\\
		u_*(x,y,z,\gamma,t)
		&:={}
		\liminf_{\substack{
				(x',y',\gamma',t')\to(x,y,\gamma,t)\\
				t'+\gamma'\leq T
		}}
		u(x',y',z,\gamma',t').
	\end{aligned}
	\]
	
	Let $\mathcal C$ denote the class of functions
	$\psi$ of $(x,y,z,\gamma,t)$ that are continuously differentiable in
	$(y,\gamma,t)$ and twice continuously differentiable in $x$. 
Now, we recall the definition of the viscosity sub- and supersolution in our case.
	
	\begin{definition}[Viscosity sub- and supersolutions]
		\label{def:viscosity-pide-qvi}
		The function $u$ is a viscosity subsolution of the PIDE--QVI if the following
		conditions hold for every fixed $z\in[0,M]$. \textcolor{black}{The maxima and minima are taken over the
respective domains and the viscosity
inequalities are imposed for $t+\gamma<T$.}
		
		\begin{enumerate}
			\item If $(x_0,y_0,z,\gamma_0,t_0)\in\mathcal D_+\textcolor{black}{\setminus\partial_T}$, $\psi\in \mathcal{C}$, and
			\[
			u^*(\cdot,\cdot,z,\cdot,\cdot)-\psi(\cdot,\cdot,z,\cdot,\cdot)
			\]
			has a strict global maximum equal to zero at
			$(x_0,y_0,z,\gamma_0,t_0)$, then
			\[
			-\bigl(
			\partial_t\psi+\mathcal L\psi-\partial_\gamma\psi
			\bigr)(x_0,y_0,z,\gamma_0,t_0)
			\leq0.
			\]
			
			\item If $(x_0,y_0,z,0,t_0)\in\mathcal D_0\textcolor{black}{\setminus\partial_T}$, $\psi\in \mathcal{C}$, and
			\[
			(x,y,t)
			\longmapsto
			u^*(x,y,z,0,t)-\psi(x,y,z,0,t)
			\]
			has a strict global maximum equal to zero at $(x_0,y_0,z,0,t_0)$, then
			\[
			\min\left(
			-\bigl(
			\partial_t\psi+\mathcal L\psi
			\bigr)(x_0,y_0,z,0,t_0),
			\ u^*(x_0,y_0,z,0,t_0)
			-(\mathcal Mu^*)^*(x_0,y_0,z,0,t_0)
			\right)
			\leq0.
			\]
			
		\end{enumerate}
		
		The function $u$ is a viscosity supersolution if the corresponding reversed
		inequalities hold.
		More precisely:
		
		\begin{enumerate}
			\item If $(x_0,y_0,z,\gamma_0,t_0)\in\mathcal D_+\textcolor{black}{\setminus\partial_T}$, $\psi\in \mathcal{C}$, and
			\[
			u_*(\cdot,\cdot,z,\cdot,\cdot)-\psi(\cdot,\cdot,z,\cdot,\cdot)
			\]
			has a strict global minimum equal to zero at $(x_0,y_0,z,\gamma_0,t_0)$, then
			\[
			-\bigl(
			\partial_t\psi+\mathcal L\psi-\partial_\gamma\psi
			\bigr)(x_0,y_0,z,\gamma_0,t_0)
			\geq0
			\]
			at that point.
			
			\item If $(x_0,y_0,z,0,t_0)\in\mathcal D_0\textcolor{black}{\setminus\partial_T}$, $\psi\in \mathcal{C}$, and
			\[
			(x,y,t)
			\longmapsto
			u_{*}(x,y,z,0,t)-\psi(x,y,z,0,t)
			\]
			has a strict global minimum equal to zero at \textcolor{black}{$(x_0,y_0,z,0,t_0)$}, then
			\[
			\min\left(
			-\bigl(
			\partial_t\psi+\mathcal L\psi
			\bigr)(x_0,y_0,\textcolor{black}{z,0},t_0),
			\ u_{*}\textcolor{black}{(x_0,y_0,z,0,t_0)}-(\mathcal Mu_*)_{*}(x_0,y_0,\textcolor{black}{z,0},t_0)
			\right)
			\geq0
			\]
			at that point.
			
		\end{enumerate}

		The function $u$ is a viscosity solution if it is both a viscosity subsolution and a
		viscosity supersolution in the above sense.
	\end{definition}
	
	We use here semicontinuous envelopes as continuity is not assumed a
	priori.
{\color{black}
For a function $h$, define the integral part
\[
\mathcal Jh(q):=\lambda\int_{\mathbb R}h(x,y+\xi,z,\gamma,t)f(\xi)\,d\xi.
\]
Since the jump measure is finite, we may equivalently use local test functions and replace $\mathcal L\psi$ at the contact point by
\[
(\mathcal L-\mathcal J)\psi+\mathcal Ju^*
\]
for subsolutions and by the corresponding expression with $\mathcal Ju_*$ for supersolutions.
}
	The following lemma lists some  consequences of the dynamic programming principle that will be used in the proof later, and they follow from the standard
	theory of optimal control.

\begin{lemma}[Dynamic programming relations]
	\label{lem:dpp-viscosity}
	Let $(x,y,z,\gamma,t)$ be an admissible initial state.
	
	\begin{enumerate}
		\item If $\gamma>0$ and $\theta$ is a stopping time
		satisfying
		$t\leq\theta\leq t+\gamma$ a.s., then
		\begin{equation}
			\label{eq:dpp-refraction}
			v(x,y,z,\gamma,t)
			=
			\mathbb E_{x,y,t}
			\left[
			e^{-r(\theta-t)}
			v\bigl(
			X_\theta,Y_\theta,z,
			\gamma-(\theta-t),\theta
			\bigr)
			\right].
		\end{equation}
		
		\item If $\gamma=0$, then
		\begin{equation}
			\label{eq:dpp-obstacle}
			v(x,y,z,0,t)
			\geq
			(\mathcal Mv)(x,y,z,0,t),
		\end{equation}
		and, for every stopping time $\theta$ with
		\textcolor{black}{$t\leq\theta\leq T$},
		\begin{equation}
			\label{eq:dpp-waiting}
			v(x,y,z,0,t)
			\geq
			\mathbb E_{x,y,t}
			\left[
			e^{-r(\theta-t)}
			v(X_\theta,Y_\theta,z,0,\theta)
			\right].
		\end{equation}
		
		\item If $\gamma=0$, then for every
		$\varepsilon>0$, there exists a stopping time
		$\theta^\varepsilon$, taking values in
		$[t,T]\cup\{\infty\}$ and representing the
		first exercise time of an admissible strategy $\pi^\varepsilon$,
		such that, for every stopping time $\eta$
		with $t\leq\eta\leq T$,
		\begin{align}
			\label{eq:dpp-first-intervention}
			v(x,y,z,0,t)-\varepsilon
			\leq
			\mathbb E_{x,y,t}\Bigl[
			&\mathbf 1_{\{\eta\leq\theta^\varepsilon\}}
			e^{-r(\eta-t)}
			v(X_\eta,Y_\eta,z,0,\eta)
			\notag\\
			&+
			\mathbf 1_{\{\theta^\varepsilon<\eta\}}
			e^{-r(\theta^\varepsilon-t)}
			(\mathcal Mv)
			(X_{\theta^\varepsilon},
			Y_{\theta^\varepsilon},z,0,
			\theta^\varepsilon)
			\Bigr].
		\end{align}
		Here $\theta^\varepsilon=\infty$
		if no exercise occurs.
	\end{enumerate}
\end{lemma}
\begin{proof}
{\color{black}
The first equality follows from the absence of exercise decisions before the waiting period has elapsed and the conditional value representation in Section 3. The inequalities in the second assertion follow by considering immediate exercise and waiting until $\theta$, respectively. For the third assertion, consider an $\varepsilon$-optimal admissible strategy. On $\{\eta\leq\theta^\varepsilon\}$ its conditional continuation reward is bounded by the value at $\eta$, and on $\{\theta^\varepsilon<\eta\}$ the immediate and continuation rewards are bounded by $\mathcal Mv$ at $\theta^\varepsilon$. The result follows from the tower property and Theorem \ref{thm:exact-optimal-strategy}. In \eqref{eq:dpp-first-intervention} the terms are evaluated only on their indicated events.
}
\end{proof}
	
	\begin{theorem}
		\label{thm:value-viscosity}
		The swing option value function $v$ \eqref{eq:value} is a viscosity
		solution of the PIDE--QVI \eqref{PIDE-QVI}-\eqref{BTC} in the sense of
		Definition \ref{def:viscosity-pide-qvi}. 
	\end{theorem}
	
	\begin{proof}
		We infer directly from \eqref{eq:value} and \eqref{assum:linear} the bound
		\[
		\begin{aligned}
			0\leq v(x,y,z,\gamma,t)
			&\leq
			(M-z)\,
			\mathbb E_{x,y,t}
			\left[
			\sup_{t\leq \varsigma\leq T}
			\bigl(X_\varsigma+Y_\varsigma-K\bigr)^+
			\right]\\
			&\leq
			C\bigl(1+|x|+|y|\bigr).
		\end{aligned}
		\]
		Thus $v$ is locally bounded and has polynomial growth of order 1. Now, fix
		$z\in[0,M]$.
{\color{black}
Since $v$ is upper semicontinuous, $v^*=v$.
Moreover, by \eqref{eq:dpp-refraction} with $\theta=t+\gamma$,
stochastic continuity and Fatou's lemma, the lower
semicontinuous envelope $v_*$ on $\mathcal D_0\setminus\partial_T$
can be obtained by considering only points with $\gamma=0$.
Hence, the approximating sequences on $\mathcal D_0$
in the proof below can be chosen with $\gamma_n=0$.
The subsequent limits follow by dominated convergence,
using the explicit representations of $X$ and $Y$
with common driving noises and the moment estimate
\eqref{assum:linear}.
}
		
		\medskip
		\noindent
		\emph{Viscosity supersolution on $\mathcal D_+\setminus\partial_T$.}
		Let $q_0=(x_0,y_0,z,\gamma_0,t_0)\in\mathcal D_+\textcolor{black}{\setminus\partial_T}$,
		and let $\psi\in\mathcal C$ be such that $v_*(\cdot,\cdot,z,\cdot,\cdot)-\psi$
		has a strict global minimum equal to zero at $q_0$. Choose $q_n=(x_n,y_n,z,\gamma_n,t_n) \longrightarrow q_0$
		such that
		\[
		v(x_n,y_n,z,\gamma_n,t_n)
		\longrightarrow
		v_*(x_0,y_0,z,\gamma_0,t_0)
		=
		\psi(q_0),
		\]
		and set $\delta_n:=v(x_n,y_n,z,\gamma_n,t_n)-\psi(q_n)$.
		Since $v\geq v_*\geq\psi$, one has
		$\delta_n\geq0$ and $\delta_n\to0$. It is possible to construct  a sequence $h_n\downarrow0$ such that (take for example $h_n=\sqrt{\delta_n + \frac{1}{n}}$ )
		\[
		h_n<\gamma_n,
		\qquad
		t_n+h_n<T,
		\qquad
		\frac{\delta_n}{h_n}\longrightarrow0.
		\]
		By the equality \eqref{eq:dpp-refraction}, it holds
		\[
		\begin{aligned}
			v(x_n,y_n,z,\gamma_n,t_n)
			=
			\mathbb E_{x_n,y_n,t_n}
			\left[
			e^{-rh_n}
			v\bigl(
			X_{t_n+h_n},Y_{t_n+h_n},z,
			\gamma_n-h_n,t_n+h_n
			\bigr)
			\right].
		\end{aligned}
		\]
		Using $v\geq v_*\geq\psi$ and applying It\^o's formula to $e^{-r(s-t_n)}\psi\bigl(X_s,Y_s,z,\gamma_n-(s-t_n),s\bigr)$ gives 
		\[
		\begin{aligned}
			\delta_n
			\geq
			\mathbb E_{x_n,y_n,t_n}
			\left[
			\int_{t_n}^{t_n+h_n}
			e^{-r(s-t_n)}
			\bigl(
			\partial_t\psi+\mathcal L\psi-\partial_\gamma\psi
			\bigr)
			\bigl(X_s,Y_s,z,\gamma_n-(s-t_n),s\bigr)
			\,ds
			\right].
		\end{aligned}
		\]
		Dividing by $h_n$ and letting $n\to\infty$ gives
		\[
		\bigl(
		\partial_t\psi+\mathcal L\psi-\partial_\gamma\psi
		\bigr)(q_0)
		\leq0.
		\]
		
		\medskip
		\noindent
		\emph{Viscosity supersolution on $\mathcal D_0\setminus\partial_T$.}
		Let $q_0=(x_0,y_0,z,0,t_0)\allowbreak\in\mathcal D_0\textcolor{black}{\setminus\partial_T}$ and $\psi\in\mathcal C$ 
		be such that $v_{*}(\cdot,\cdot,z,\textcolor{black}{0},\cdot)-\psi(\cdot,\cdot,z,0,\cdot)$ 
		has a strict global minimum equal to zero at $(x_0,y_0,z,0,t_0)$. Choose
		$(x_n,y_n,t_n)\to(x_0,y_0,t_0)$ such that
		\[
		v(x_n,y_n,z,0,t_n)
		\longrightarrow
		v_{*}(x_0,y_0,z,0,t_0)
		=
		\psi(q_0),
		\]
		and set
		\[
		\delta_n
		:=
		v(x_n,y_n,z,0,t_n)-\psi(x_n,y_n,z,0,t_n).
		\]
		Then $\delta_n\geq0$ and $\delta_n\to0$. Similarly, we take $h_n\downarrow0$ such that
		\[
		t_n+h_n<T,
		\qquad
		\frac{\delta_n}{h_n}\longrightarrow0.
		\]
		By the inequality \eqref{eq:dpp-waiting},
		\[
		v(x_n,y_n,z,0,t_n)
		\geq
		\mathbb E_{x_n,y_n,t_n}
		\left[
		e^{-rh_n}
		v(X_{t_n+h_n},Y_{t_n+h_n},z,0,t_n+h_n)
		\right].
		\]
		Since $v\geq v_{*}\geq\psi$ on the exercise boundary, It\^o's formula gives analogously as above
		\[
		\bigl(
		\partial_t\psi+\mathcal L\psi
		\bigr)(q_0)
		\leq0.
		\]
		Furthermore, immediate exercise implies by \eqref{eq:dpp-obstacle}
		\[
		v(x_n,y_n,z,0,t_n)
		\geq
		(\mathcal Mv)(x_n,y_n,z,0,t_n).
		\]
		Since $v\geq v_*$ and $\mathcal M$ preserves monotonicity, it follows that $\mathcal Mv\geq\mathcal Mv_*$. Taking the lower limit yields
		\[
		v_{*}(x_0,y_0,z,0,t_0)
		\geq
		(\mathcal Mv_*)_{*}(x_0,y_0,z,0,t_0).
		\]
		
		\medskip
		\noindent
		\emph{Viscosity subsolution on $\mathcal D_+\setminus\partial_T$.}
		Let $q_0=(x_0,y_0,z,\gamma_0,t_0)\in\mathcal D_+\textcolor{black}{\setminus\partial_T}$,
		and let $\psi\in\mathcal C$ be such that $v^*(\cdot,\cdot,z,\cdot,\cdot)-\psi$
		has a strict global maximum equal to zero at $q_0$. Similarly as before, consider
		$q_n=(x_n,y_n,z,\gamma_n,t_n)\to q_0$ such that
		\[
		v(x_n,y_n,z,\gamma_n,t_n)
		\longrightarrow
		v^*(x_0,y_0,z,\gamma_0,t_0)
		=
		\psi(q_0),
		\]
		and set
		\[
		\delta_n
		:=
		v(x_n,y_n,z,\gamma_n,t_n)-\psi(q_n).
		\]
		Then $\delta_n\leq0$ and $\delta_n\to0$. Moreover, we take  $h_n\downarrow0$ such that
		\[
		h_n<\gamma_n,
		\qquad
		t_n+h_n<T,
		\qquad
		\frac{|\delta_n|}{h_n}\longrightarrow0.
		\]
		By the equality \eqref{eq:dpp-refraction} and the inequality
		$v\leq v^*\leq\psi$,
		\[
		\begin{aligned}
			\delta_n
			\leq
			\mathbb E_{x_n,y_n,t_n}
			\left[
			\int_{t_n}^{t_n+h_n}
			e^{-r(s-t_n)}
			\bigl(
			\partial_t\psi+\mathcal L\psi-\partial_\gamma\psi
			\bigr)
			\bigl(X_s,Y_s,z,\gamma_n-(s-t_n),s\bigr)
			\,ds
			\right].
		\end{aligned}
		\]
		Dividing by $h_n$ and letting $n\to\infty$ gives
		\[
		\bigl(
		\partial_t\psi+\mathcal L\psi-\partial_\gamma\psi
		\bigr)(q_0)
		\geq0,
		\]
		which is the required subsolution inequality.
		
		\medskip
		\noindent
		\emph{Viscosity subsolution on $\mathcal D_0\setminus\partial_T$.}
		Let $q_0=(x_0,y_0,z,0,t_0)\allowbreak\in\mathcal D_0\textcolor{black}{\setminus\partial_T}$,
		and $\psi\in\mathcal C$ be such that $v^*(x,y,z,0,t)-\psi(x,y,z,0,t)$ has a strict global maximum equal to zero at $(x_0,y_0,z,0,t_0)$.
		If
		\[
		v^*(x_0,y_0,z,0,t_0)
		-(\mathcal Mv^*)^*(x_0,y_0,z,0,t_0)
		\leq0,
		\]
		then the subsolution inequality holds immediately. We therefore assume that
		\begin{equation}
			\label{eq:strict-obstacle-gap}
			v^*(x_0,y_0,z,0,t_0)
			-(\mathcal Mv^*)^*(x_0,y_0,z,0,t_0)
			>0.
		\end{equation}
		By upper semicontinuity, there exists a compact neighbourhood
		$U\subset\mathbb R^2\times[0,T[$ of $(x_0,y_0,t_0)$ \textcolor{black}{relative to this domain} and $\kappa> 0$ such that
		\begin{equation}
			\label{eq:local-obstacle-gap}
			(\mathcal Mv)(x,y,z,0,t)
			\leq
			(\mathcal Mv^*)^*(x,y,z,0,t)
			\leq
			\psi(x,y,z,0,t)-3\kappa,
			\qquad
			(x,y,t)\in U.
		\end{equation}
		Again, we choose $(x_n,y_n,t_n)\to(x_0,y_0,t_0)$ \textcolor{black}{such that $v(x_n,y_n,z,0,t_n)\to v^*(x_0,y_0,z,0,t_0)$, and set}
		\[
		\delta_n
		:=
		v(x_n,y_n,z,0,t_n)-\psi(x_n,y_n,z,0,t_n).
		\]
		Then, $\delta_n\leq0$ and $\delta_n\to0$. Take $h_n\downarrow0$ and
		$\varepsilon_n\downarrow0$ such that
		\[
		(x_n,y_n,t_n)\in U,
		\qquad
		t_n+h_n<T,
		\qquad
		\frac{|\delta_n|+\varepsilon_n}{h_n}
		\longrightarrow0.
		\]
		Define
		\[
		\eta_n
		:=
		\inf\left\{
		\varsigma\geq t_n:(X_\varsigma,Y_\varsigma,\varsigma)\notin U
		\right\}
		\wedge(t_n+h_n).
		\]
		Consider the strategy $\pi^{\varepsilon_n}$ with $\theta_n$ its
		first exercise time and set $\rho_n:=\eta_n\wedge\theta_n$.
		By the inequalities \eqref{eq:dpp-first-intervention} \textcolor{black}{with $\eta=\eta_n$} and \eqref{eq:local-obstacle-gap},
		\begin{equation}
			\label{eq:key-boundary-estimate}
			\begin{aligned}
				v(x_n,y_n,z,0,t_n)-\varepsilon_n
				\leq{}&
				\mathbb E_{x_n,y_n,t_n}
				\left[
				e^{-r(\rho_n-t_n)}
				\psi(X_{\rho_n},Y_{\rho_n},z,0,\rho_n)
				\right]\\
				&-3\kappa e^{-rT}\,
				\mathbb P_{x_n,y_n,t_n}
				\bigl(\theta_n<\eta_n\bigr).
			\end{aligned}
		\end{equation}
		Set
		\[
		\begin{aligned}
			R_n
			:={}&
			\mathbb E_{x_n,y_n,t_n}
			\left[
			e^{-r(\rho_n-t_n)}
			\psi(X_{\rho_n},Y_{\rho_n},z,0,\rho_n)
			\right]
			-\psi(x_n,y_n,z,0,t_n).
		\end{aligned}
		\]
		Applying It\^o's formula gives
		\begin{equation}
			\label{eq:Rn-Ito}
			R_n
			=
			\mathbb E_{x_n,y_n,t_n}
			\left[
			\int_{t_n}^{\rho_n}
			e^{-r(s-t_n)}
			\bigl(
			\partial_t\psi+\mathcal L\psi
			\bigr)(X_s,Y_s,z,0,s)
			\,ds
			\right].
		\end{equation}
		Since $0\leq \rho_n- t_n\leq h_n$ and $\psi$ is smooth, then $|R_n|\leq Ch_n\longrightarrow 0$.
		Using $v(x_n,y_n,z,0,t_n)=\psi(x_n,y_n,z,0,t_n)+\delta_n$
		in \eqref{eq:key-boundary-estimate} yields
		\[
		3\kappa e^{-rT}\,
		\mathbb P_{x_n,y_n,t_n}
		\bigl(\theta_n<\eta_n\bigr)
		\leq
		R_n-\delta_n+\varepsilon_n.
		\]
		Consequently,
		\begin{equation}
			\label{eq:early-intervention-vanishes}
			\mathbb P_{x_n,y_n,t_n}
			\bigl(\theta_n<\eta_n\bigr)
			\longrightarrow0.
		\end{equation}
		
		Consider $d>0$ such that
		\[
		\left\{
		(x,y,t):
		|x-x_0|+|y-y_0|+|t-t_0|<2d
		\right\}
		\textcolor{black}{\cap(\mathbb R^2\times[0,T])}\subset U.
		\]
		For sufficiently large $n$,
		\[
		|x_n-x_0|+|y_n-y_0|+|t_n-t_0|+h_n<d.
		\]
		Hence
		\[
		\{\eta_n<t_n+h_n\}
		\subseteq
		\left\{
		\sup_{t_n\leq s\leq t_n+h_n}
		\bigl(
		|X_s-x_n|+|Y_s-y_n|
		\bigr)
		\geq d
		\right\},
		\]
		which implies that
		\begin{equation}\label{eq:exit-probability-vanishes}
			\mathbb P_{x_n,y_n,t_n}
			\bigl(\eta_n<t_n+h_n\bigr)
			\leq
			\mathbb P_{x_n,y_n,t_n}
			\left(
			\sup_{t_n\leq s\leq t_n+h_n}
			\bigl(
			|X_s-x_n|+|Y_s-y_n|
			\bigr)
			\geq d
			\right)
			\longrightarrow0.  
		\end{equation}
		We have
		\[
		\begin{aligned}
			0\leq
			1-
			\frac{
				\mathbb E_{x_n,y_n,t_n}
				[\rho_n-t_n]
			}{h_n}
			=
			\mathbb E_{x_n,y_n,t_n}
			\left[
			\frac{h_n-(\rho_n-t_n)}{h_n}
			\right]
			\leq
			\mathbb P_{x_n,y_n,t_n}
			\bigl(\rho_n<t_n+h_n\bigr).
		\end{aligned}
		\]
		As $\{\rho_n<t_n+h_n\}
		\subseteq
		\{\theta_n<\eta_n\}
		\cup
		\{\eta_n<t_n+h_n\}$, consequently
		\[
		\begin{aligned}
			0\leq
			1-
			\frac{
				\mathbb E_{x_n,y_n,t_n}
				[\rho_n-t_n]
			}{h_n}\leq
			\mathbb P_{x_n,y_n,t_n}
			\bigl(\theta_n<\eta_n\bigr)
			+
			\mathbb P_{x_n,y_n,t_n}
			\bigl(\eta_n<t_n+h_n\bigr).
		\end{aligned}
		\]
		Hence, by the limits \eqref{eq:early-intervention-vanishes} and \eqref{eq:exit-probability-vanishes}, we get
		\begin{equation}
			\label{eq:rho-full-time}
			\frac{
				\mathbb E_{x_n,y_n,t_n}[\rho_n-t_n]
			}{h_n}
			\longrightarrow1.
		\end{equation}
		
		Denote
		\[
		F_\psi(x,y,t)
		:=
		\bigl(
		\partial_t\psi+\mathcal L\psi
		\bigr)(x,y,z,0,t).
		\]
		It follows from \eqref{eq:Rn-Ito} that
		\[
		\begin{aligned}
			\frac{R_n}{h_n}
			-F_\psi(x_0,y_0,t_0)
			={}&
			\mathbb E_{x_n,y_n,t_n}
			\left[
			\frac{1}{h_n}
			\int_{t_n}^{\rho_n}
			\Bigl(
			e^{-r(s-t_n)}F_\psi(X_s,Y_s,s)
			-F_\psi(x_0,y_0,t_0)
			\Bigr)
			\,ds
			\right]\\
			&+
			F_\psi(x_0,y_0,t_0)
			\left(
			\frac{
				\mathbb E_{x_n,y_n,t_n}[\rho_n-t_n]
			}{h_n}
			-1
			\right).
		\end{aligned}
		\]
		The second term converges to zero by \eqref{eq:rho-full-time} and the first term
		converges to zero by dominated convergence. Therefore,
		\begin{equation}
			\label{eq:Rn-limit}
			\frac{R_n}{h_n}
			\longrightarrow
			\bigl(
			\partial_t\psi+\mathcal L\psi
			\bigr)(x_0,y_0,z,0,t_0).
		\end{equation}
		The positivity of the probability in
		\eqref{eq:key-boundary-estimate} gives
		\[
		R_n\geq\delta_n-\varepsilon_n.
		\]
		After division by $h_n$ and passage to the limit, we obtain
		\[
		\bigl(
		\partial_t\psi+\mathcal L\psi
		\bigr)(x_0,y_0,z,0,t_0)
		\geq0.
		\]	
{\color{black}
\emph{Boundary and terminal conditions.} The boundary conditions follow from the contract constraints. In addition, for fixed $z$ both envelopes agree with the value prescribed on $\partial_T$. Indeed, when $0\leq T-(t+\gamma)<\tau(\underline L)$, at most one exercise can occur on $]t,T]$. Consequently,
\[
\begin{aligned}
e^{-r(T-t)}\varphi(z)\mathbb E_{x,y,t}[(X_T+Y_T-K)^+]&\leq v(x,y,z,\gamma,t)\\
&\leq e^{-r\gamma}\varphi(z)\mathbb E_{x,y,t}\left[\sup_{t+\gamma\leq \varsigma\leq T}(X_\varsigma+Y_\varsigma-K)^+\right].
\end{aligned}
\]
Both bounds converge to the prescribed value as $t+\gamma\to T$ within $\mathcal D$, for fixed $z$, by stochastic continuity and the moment estimate. On $\partial_M$ the value is zero for fixed $z$. 
} 

Combining the preceding steps proves that $v^*$ is a viscosity subsolution and
		$v_*$ is a viscosity supersolution. Hence $v$ is a viscosity solution in the sense
		of Definition \ref{def:viscosity-pide-qvi}.
	\end{proof}
	
	\subsection{\textcolor{black}{Comparison principle and uniqueness}}
	\label{subsec:comparison-principle}
	
	We next establish a comparison result in order to show the uniqueness of the viscosity solution. The proof follows the standard viscosity comparison strategy for control problems; see
	\cite{UserGuide,BarlesImbert2008,Seydel2009}. However, to adapt the technique to our special case of a coupled PIDE--QVI problem, we need an additional result stated as Lemma \ref{lem:inactive-obstacle} to handle the coupling property of the problem.
{\color{black}
To account for possible discontinuities induced by the waiting constraints and the finite maturity, we subsequently employ a temporal and spatial shift in the comparison argument, see Theorem \ref{cor:uniqueness-pide-qvi}.
}

The payoff \textcolor{black}{$H((x,y),a)=a(x+y-K)$}, and consequently, the option value $v$ have a polynomial growth of $q=1$.
\textcolor{black}{As stated above,} we assume that the jump density has the following finite moment
\begin{equation}\label{assum:moment}
\mathbb E(|J_t|^m)<\infty,\quad \text{for some} \; m\geq 2,
\end{equation}
and $\mu$ the seasonality function is bounded and Lipschitz on $[0,T]$.

	\begin{lemma}
		\label{lem:comparison-barrier}
		There exist constants \(\rho>0\), \(c>0\), and a function $B$ on $\mathbb R^2\times[0,T]$ given by
		\[
		B(x,y,t)
		:=
		e^{-\rho t}\bigl(1+x^2+y^2\bigr)^{m/2},
		\]
		such that
		\begin{equation}
			\label{eq:strict-barrier}
			(\partial_t+\mathcal L+r)B
			\leq
			-cB.
		\end{equation}
	\end{lemma}
	
	\begin{proof}
		Set
		\[
		U(x,y):=1+x^2+y^2.
		\]
		Then
		\[
		\partial_tB=-\rho B,
		\qquad
		\partial_xB=mxU^{-1}B,
		\qquad
		\partial_yB=myU^{-1}B,
		\]
		and
		\[
		\partial_{xx}B
		=
		\left(
		mU^{-1}+m(m-2)x^2U^{-2}
		\right)B.
		\]
		Since \(\mu\) is bounded, the diffusion and drift terms satisfy for a constant \(C>0\)
		\[
			\frac{\sigma^2}{2}\partial_{xx}B
			+\alpha\bigl(\mu(t)-x\bigr)\partial_xB
			-\beta y\partial_yB
			\leq
			CB.
		\]
		Moreover,
		\[
		1+x^2+(y+\xi)^2
		\leq
		C\bigl(1+x^2+y^2\bigr)\bigl(1+|\xi|^2\bigr),
		\]
		and therefore
		\[
		B(x,y+\xi,t)
		\leq
		CB(x,y,t)\bigl(1+|\xi|^m\bigr).
		\]
		Hence, with the moment assumption \eqref{assum:moment}, we get 
		\[
		\mathcal JB
		\leq
		CB.
		\]
		Consequently,
		\[
		(\partial_t+\mathcal L+r)B
		\leq
		\bigl(-\rho+C\bigr)B.
		\]
		Choosing \(\rho>C\) sufficiently large proves
		\eqref{eq:strict-barrier}.
	\end{proof}
	
Let $u$ and $w$ be \textcolor{black}{jointly upper semicontinuous and lower semicontinuous for fixed $z$}, respectively, and \textcolor{black}{both of linear growth. We assume $u\leq w$ outside $\mathcal D$ and joint upper semicontinuity of the extension of $u$.} 

For $\varepsilon>0$ and $q\in\mathcal D$, define
\[
\Delta_\varepsilon(q):=u(q)-w(q)-2\varepsilon B(q),
\]
with $B(q):=B(x,y,t)$. For every fixed $z\in[0,M]$, let
\[
\mathcal K_\varepsilon(z):=
\operatorname*{arg\,max}_{\substack{
q\in\mathcal D\\ z\text{ fixed}}}
\Delta_\varepsilon(q).
\]

\begin{lemma}\label{lem:inactive-obstacle}
    Assume that
    \[
    \sup_{\mathcal D}\Delta_\varepsilon>0.
    \]
    Then there exists $\hat z\in[0,M]$ such that
    $\mathcal K_\varepsilon(\hat z)$ is a non-empty
    compact set and
    $\Delta_\varepsilon(\hat q)>0$ for every
    $\hat q\in\mathcal K_\varepsilon(\hat z)$.
    Moreover, if $u\leq w$ on $\partial_T\cup\partial_M$
    and $w\geq\mathcal Mw$ on $\mathcal D_0$, then
    \[
    \hat\gamma>0
    \qquad\text{or}\qquad
    u(\hat q)>(\mathcal Mu)(\hat q).
    \]
\end{lemma}

\begin{proof}
    Since $\sup_{\mathcal D}\Delta_\varepsilon>0$, set
    \[
    z_\varepsilon:=
    \sup\left\{z\in[0,M]:
    \Delta_\varepsilon(x,y,z,\gamma,t)>0
    \text{ for some }(x,y,z,\gamma,t)\in\mathcal D
    \right\}.
    \]
    By definition of $z_\varepsilon$, there exists
    $\hat z>z_\varepsilon-\underline L$ such that
    $\Delta_\varepsilon$ is strictly positive at some
    point with $z=\hat z$.

    By the semicontinuity of $u$ and $w$ for fixed $z$,
    their growth conditions and the coercivity of $B$,
    $\mathcal K_\varepsilon(\hat z)$ is a non-empty
    compact set. Let
    $\hat q=(\hat x,\hat y,\hat z,\hat\gamma,\hat t)
    \in\mathcal K_\varepsilon(\hat z)$.
    By construction, $\Delta_\varepsilon(\hat q)>0$.

    Suppose that $\hat\gamma=0$ and
    $u(\hat q)\leq(\mathcal Mu)(\hat q)$.
    By the upper semicontinuity of $u$, the continuity
    of $\tau$ and the compactness of $A(\hat z)$,
    there exists an admissible amount $a^*\in A(\hat z)$
    such that
    \[
    u(\hat q)
    \leq
    a^*(\hat x+\hat y-K)+u(\hat q^{a^*}),
    \]
    where
    \[
    \hat q^{a^*}:=
    (\hat x,\hat y,\hat z+a^*,\tau(a^*),\hat t).
    \]
    On the other hand, since $w\geq\mathcal Mw$, we have
    \[
    w(\hat q)
    \geq
    a^*(\hat x+\hat y-K)+w(\hat q^{a^*}).
    \]
    Subtracting these two inequalities yields
    \[
    u(\hat q)-w(\hat q)
    \leq
    u(\hat q^{a^*})-w(\hat q^{a^*}).
    \]
    Since $u\leq w$ on $\partial_T\cup\partial_M$
    and outside $\mathcal D$, and
    $u(\hat q)-w(\hat q)>0$, we necessarily have
    $\hat q^{a^*}\in\mathcal D\setminus
    (\partial_T\cup\partial_M)$.

    Moreover, since $B(\hat q^{a^*})=B(\hat q)$,
    it follows that
    \[
    \Delta_\varepsilon(\hat q^{a^*})
    \geq\Delta_\varepsilon(\hat q)>0.
    \]
    However, by the choice of $\hat z$ and since
    $a^*\geq\underline L$, we have
    \[
    \hat z+a^*
    \geq\hat z+\underline L
    >z_\varepsilon,
    \]
    which contradicts the definition of $z_\varepsilon$.
    Hence,
    \[
    \hat\gamma>0
    \qquad\text{or}\qquad
    u(\hat q)>(\mathcal Mu)(\hat q),
    \]
    which concludes the proof.
\end{proof}
	
\begin{theorem}[Comparison principle]
\label{thm:comparison-pide-qvi}
Let $u$ be an upper semicontinuous viscosity subsolution and let $w$ be a lower semicontinuous viscosity supersolution of the PIDE--QVI. Assume that
\[
u\leq w\qquad\text{on }\partial_T\cup\partial_M,
\qquad\textcolor{black}{w\geq\mathcal Mw\quad\text{on }\mathcal D_0}.
\]
Then
\[
u\leq w\qquad\text{on }\mathcal D.
\]
\end{theorem}

\begin{proof}
		Suppose, for contradiction, that there exists $\bar q\in\mathcal D$ such that $u(\bar q)-w(\bar q)>0$.
		Choose \(\delta>0\) such that
		\[
		u(\bar q)-w(\bar q)>2\delta.
		\]
		For \(\varepsilon>0\) sufficiently small,
		\[
		2\varepsilon B(\bar q)<\delta,
		\]
		and hence
		\begin{equation}
			\label{eq:positive-penalized-maximum}
			\textcolor{black}{\sup_{\mathcal D}}\Delta_\varepsilon
			\geq
			\delta
			>0.
		\end{equation}
		By Lemma \ref{lem:inactive-obstacle}, for $\hat q\in\mathcal K_\varepsilon$, it holds that
		\begin{equation}
			\label{eq:inactive-at-qhat}
			\hat\gamma>0
			\qquad\text{or}\qquad
			u(\hat q)>(\mathcal Mu)(\hat q).
		\end{equation}
		
		Fix \(\zeta>0\). For \(n\geq1\), define for $q,\widetilde q\in \mathcal D$
		\[
		\begin{aligned}
			\Phi_n(q,\widetilde q)
			:=
			u(q)-w(\widetilde q)
			-\frac n2|q-\widetilde q|^2 -\varepsilon\bigl(B(q)+B(\widetilde q)\bigr)
			-\zeta|q-\hat q|^2.
		\end{aligned}
		\]
		Let $(q_n,\widetilde q_n)$
		be a maximiser of \(\Phi_n\) on \textcolor{black}{$\mathcal D\times\mathcal D$ restricted to $z=\widetilde z=\hat z$ and, if $\hat\gamma=0$, to $\gamma=\widetilde\gamma=0$.} Applying Lemma 3.1 in \cite{UserGuide} to 
		\[
		U(q)=u(q)-\varepsilon B(q)-\zeta|q-\hat q|^2,
		\qquad
		V(\widetilde q)=w(\widetilde q)+\varepsilon B(\widetilde q)
		\]
		gives
		\begin{equation}
			\label{eq:doubling-convergence}
			q_n\longrightarrow\hat q,
			\qquad
			\widetilde q_n\longrightarrow\hat q,
			\qquad
			n|q_n-\widetilde q_n|^2\longrightarrow0.
		\end{equation}
		As, by maximality, $\Phi_n(q_n,\widetilde q_n)\geq \Phi_n(\hat q,\hat q)$, we obtain 
		\[
		\liminf_{n\to\infty}( u(q_n)-w(\widetilde{q}_n))\geq u(\hat{q})-w(\hat{q}).
		\]
		On the other hand, semicontinuity yields
		\[
		\limsup_{n\to\infty}( u(q_n)-w(\widetilde{q}_n))\leq u(\hat{q})-w(\hat{q}).
		\]
		Thus, by combining both inequalities, 
		\[
		u(q_n)-w(\widetilde{q}_n)\longrightarrow u(\hat{q})-w(\hat{q}).
		\]
		Using the limit above with the semicontinuity gives
		\begin{equation}
			\label{eq:value-convergence-comparison}
			u(q_n)\longrightarrow u(\hat q),
			\qquad
			w(\widetilde q_n)\longrightarrow w(\hat q).
		\end{equation}
		Since $\hat q$ lies away from $\partial_T$, so do $q_n$ and $\widetilde q_n$ for sufficiently large $n$. \textcolor{black}{Furthermore,} suppose along a subsequence, for which $\gamma_n=0$, that
		\[
		u(q_n)\leq(\mathcal Mu)(q_n).
		\]
		\textcolor{black}{Since $u$ is upper semicontinuous, so is $\mathcal Mu$ by compactness of $A(z)$.} Hence
		\[
		u(\hat q)
		=
		\lim_{n\to\infty}u(q_n)
		\leq
		\limsup_{n\to\infty}(\mathcal Mu)(q_n)
		\leq
		(\mathcal Mu)(\hat q),
		\]
		contradicting \eqref{eq:inactive-at-qhat}. Therefore, for all sufficiently
		large \(n\),
		\begin{equation}
			\label{eq:differential-branch-subsolution}
			\gamma_n>0
			\qquad\text{or}\qquad
			u(q_n)>(\mathcal Mu)(q_n).
		\end{equation}
		Next, we apply Ishii's lemma, see Theorem 3.2 in \cite{UserGuide}, to the maximum point
		\((q_n,\widetilde q_n)\). Consider
		\[
		\Psi_n(q_n,\widetilde q_n)
		=
		\frac n2|q_n-\widetilde q_n|^2
		+\varepsilon(B(q_n)+B(\widetilde q_n))
		+\zeta|q_n-\textcolor{black}{\hat q}|^2,
		\]
		then there exist the \textcolor{black}{closed semijets}
		\[
		(p_n,\mathsf X_n)
		\in
		\overline J^{2,+}u(q_n),
		\qquad
		(\widetilde p_n,\mathsf Y_n)
		\in
		\overline J^{2,-}w(\widetilde q_n),
		\]
		with
		\[
		p_n=D_{q_n}\Psi_n(q_n,\widetilde q_n),
		\qquad
		\widetilde p_n=-D_{\widetilde q_n}\Psi_n(q_n,\widetilde q_n).
		\]
{\color{black}
They satisfy the matrix inequality
\[
\begin{pmatrix}\mathsf X_n&0\\0&-\mathsf Y_n\end{pmatrix}
\leq A_n+\frac1nA_n^2,\qquad A_n=D^2\Psi_n(q_n,\widetilde q_n).
\]
}
		Since the diffusion acts only in the \(x\)-direction, \textcolor{black}{applying this inequality to $(e_x,e_x)$, where $e_x$ is the unit vector in the $x$-direction, gives}
		\begin{equation}
			\label{eq:ishii-x-comparison}
			\begin{aligned}
				(\mathsf X_n)_{xx}
				-(\mathsf Y_n)_{\widetilde x\widetilde x}
				\leq{}&
				\varepsilon\partial_{xx}B(q_n)
				+\varepsilon\partial_{xx}B(\widetilde q_n)
				+2\zeta\textcolor{black}{+O(n^{-1})}.
			\end{aligned}
		\end{equation}
{\color{black}
The terms proportional to $n$ in $A_n$ annihilate $(e_x,e_x)$, and the remaining terms are bounded along the convergent sequences.
}
		
		For a jet \((p,\mathsf X)\), set
		\[
		\begin{aligned}
			\mathcal L_{\mathrm{loc}}^{p,\mathsf X}h(q)
			:={}&
			\frac{\sigma^2}{2}\mathsf X_{xx}
			+\alpha\bigl(\mu(t)-x\bigr)p_x
			-\beta y p_y
			-(r+\lambda)h(q),
		\end{aligned}
		\]
		and, for the variables $\chi=t,\, x,\, y,\, \gamma$, 
		\begin{equation}\label{eq:pn}
			\begin{split}
				p_n^\chi
				&={}
				n(\chi_n-\widetilde \chi_n)
				+\varepsilon \partial_\chi B(q_n)
				+2\zeta(\chi_n-\hat \chi),\\
				\widetilde p_n^\chi
				&={}
				n(\chi_n-\widetilde \chi_n)
				-\varepsilon \partial_\chi B(\widetilde q_n),
			\end{split}
		\end{equation}	
		where $\partial_\gamma B(q)=0$.
		In particular,
		\begin{equation}
			\label{eq:time-component-comparison}
			p_n^\chi-\widetilde p_n^\chi
			=
			\varepsilon\bigl(\partial_\chi B(q_n)+\partial_\chi B(\widetilde q_n)\bigr)
			+2\zeta(\chi_n-\hat \chi).
		\end{equation}
		
		The viscosity inequalities in Definition \ref{def:viscosity-pide-qvi} give
		\begin{equation}
			\label{eq:subsolution-jet-comparison}
			-p_n^t
			-\mathcal L_{\mathrm{loc}}^{p_n,\mathsf X_n}u(q_n)
			-\mathcal Ju(q_n)
			+p_n^\gamma\mathbf 1_{\{\gamma_n>0\}}
			\leq0,
		\end{equation}
		and
		\begin{equation}
			\label{eq:supersolution-jet-comparison}
			-\widetilde p_n^t
			-\mathcal L_{\mathrm{loc}}^{\widetilde p_n,\mathsf Y_n}
			w(\widetilde q_n)
			-\mathcal Jw(\widetilde q_n)
			+\widetilde p_n^\gamma
			\mathbf 1_{\{\widetilde\gamma_n>0\}}
			\geq0.
		\end{equation}
		
%
By the equalities \eqref{eq:pn},
		\begin{align*}
			p_n^\gamma\mathbf 1_{\{\gamma_n>0\}}
			-\widetilde p_n^\gamma
			\mathbf 1_{\{\widetilde\gamma_n>0\}} &=
			\left(
			n(\gamma_n-\widetilde\gamma_n)+2\zeta(\gamma_n-\hat\gamma)
			\right)\mathbf 1_{\{\gamma_n>0\}}
			-
			n(\gamma_n-\widetilde\gamma_n)\mathbf 1_{\{\widetilde\gamma_n>0\}} \\
			& \ge
			2\zeta(\gamma_n-\hat\gamma)
			\mathbf 1_{\{\gamma_n>0\}}.
		\end{align*}
		Since $q_n \to \hat{q}$, which includes $\gamma_n\to \hat \gamma$, then $\zeta(\gamma_n-\hat\gamma)
		\mathbf 1_{\{\gamma_n>0\}}\to 0$ as $n \to \infty$. 
		
		We next estimate the nonlocal terms. For \(\xi\in\mathbb R\), define
		\[
			q_n^\xi
			:={}
			q_n+(0,\xi,0,0,0) \quad \text{and}\quad
			\widetilde q_n^\xi
			:={}
			\widetilde q_n+(0,\xi,0,0,0).
		\]
		The maximality of \((q_n,\widetilde q_n)\) gives
		\[
		\Phi_n(q_n^\xi,\widetilde q_n^\xi)
		\leq
		\Phi_n(q_n,\widetilde q_n).
		\]
		Using the previous inequality and  $|q_n^\xi-\widetilde q_n^\xi|^2
		=
		|q_n-\widetilde q_n|^2$ gives
		\begin{align}
			\label{eq:nonlocal-maximum-estimate}
			\mathcal Ju(q_n)-\mathcal Jw(\widetilde q_n)
			\leq{}&
			\lambda\bigl(u(q_n)-w(\widetilde q_n)\bigr) + \varepsilon\bigl(\mathcal JB(q_n)-\lambda B(q_n)\bigr)\notag\\
			&+
			\varepsilon\bigl(\mathcal JB(\widetilde q_n)
			-\lambda B(\widetilde q_n)\bigr)
			+\mathcal I_{\zeta,n},
		\end{align}
		where
		\[
		\mathcal I_{\zeta,n}
		=
		\zeta\lambda
		\int_{\mathbb R}
		\left(
		2(y_n-\hat y)\xi+\xi^2
		\right)f(\xi)\,d\xi.
		\]
		The moment assumption \eqref{assum:moment} and \(y_n\to\hat y\) imply
		\begin{equation}
			\label{eq:I-zeta-bound}
			|\mathcal I_{\zeta,n}|
			\leq
			C\zeta
		\end{equation}
		for sufficiently large \(n\).
		
		Subtracting \eqref{eq:subsolution-jet-comparison} from \eqref{eq:supersolution-jet-comparison}, and using
		\eqref{eq:ishii-x-comparison}--\eqref{eq:I-zeta-bound}, yields
		\begin{align}
			\label{eq:comparison-master-estimate}
			r\bigl(u(q_n)-w(\widetilde q_n)\bigr)
			\leq{}&
			\varepsilon(\partial_t+\mathcal L+r)B(q_n)+
			\varepsilon(\partial_t+\mathcal L+r)B(\widetilde q_n)\notag\\
			&+
			Cn|q_n-\widetilde q_n|^2
			+\textcolor{black}{C\zeta+o(1)},
		\end{align}
		where the term $Cn|q_n-\widetilde q_n|^2$ originates from the convection terms in the $x$- and $y$-direction. In particular, the Lipschitz property of $\mu$ gives
		\[
		n\left|
		\alpha\bigl(\mu(t_n)-x_n\bigr)
		-\alpha\bigl(\mu(\widetilde t_n)-\widetilde x_n\bigr)
		\right|
		|x_n-\widetilde x_n|
		\leq
		Cn|q_n-\widetilde q_n|^2,
		\]
		and the corresponding estimate for the $y$-direction is immediate. 
		
		Letting \(n\to\infty\) and using
		\eqref{eq:doubling-convergence},
		\eqref{eq:value-convergence-comparison}, and
		Lemma \ref{lem:comparison-barrier}, we obtain
		\[
		\begin{aligned}
			r\bigl(u(\hat q)-w(\hat q)\bigr)
			&\leq
			2\varepsilon(\partial_t+\mathcal L+r)B(\hat q)
			+C\zeta\\
			&\leq
			-2\varepsilon cB(\hat q)+C\zeta.
		\end{aligned}
		\]
        
		Letting \(\zeta\downarrow0\) gives
		\[
		r\bigl(u(\hat q)-w(\hat q)\bigr)
		\leq
		-2\varepsilon cB(\hat q)
		<0.
		\]
		On the other hand, \textcolor{black}{the choice of $\hat q$ implies}
		\[
		u(\hat q)-w(\hat q)=
		\Delta_\varepsilon(\hat q)
		+2\varepsilon B(\hat q)>0.
		\]
		Since \(r\geq0\), we get a contradiction. Therefore $\sup_{\mathcal D}(u-w)\leq0$,
		and hence
\begin{equation}\label{eq:shift-comparison}
 u\leq w\qquad\text{on }\mathcal D,
\end{equation}
which concludes the proof.
\end{proof}

{\color{black}
Uniqueness within the class of continuous viscosity solutions
follows directly from Theorem \ref{thm:comparison-pide-qvi}.
In the present setting, however, the viscosity supersolution
property only yields $w_*\geq(\mathcal Mw_*)_*$, whereas
the comparison principle requires the stronger inequality
$w_*\geq\mathcal Mw_*$.

The difficulty arises from the behaviour of the exercise
operator near maturity. Indeed, if $t+\tau(a)=T$, the
continuation value associated with exercising an amount $a$ at time
$t$ may be strictly positive, whereas it is zero when the
same amount is exercised at any later time $t+h$, $h>0$,
since $t+h+\tau(a)>T$.
Thus, extending $w_*$ by zero beyond maturity may destroy
its lower semicontinuity at the terminal boundary.
As a consequence, $\mathcal Mw_*$ need not be lower
semicontinuous, and the inequality
$w_*\geq(\mathcal Mw_*)_*$ does not, in general, imply
$w_*\geq\mathcal Mw_*$.

To overcome this difficulty, we introduce a suitable
time and space shift that allows us to recover the obstacle
inequality required by the comparison principle.
For uniqueness, we consider non-negative, jointly upper semicontinuous
viscosity solutions $u$ of linear growth satisfying \eqref{BTC} and
\[
u\geq\mathcal Mu\quad\text{on }\mathcal D_0,
\qquad
u_*=u\quad\text{on }\partial_T.
\]
}

\begin{theorem}[Uniqueness]
\label{cor:uniqueness-pide-qvi}
The swing option value function \eqref{eq:value} is the unique
viscosity solution of \eqref{PIDE-QVI} satisfying the above conditions.
\end{theorem}
\begin{proof}
{\color{black}
Existence follows from Theorem \ref{thm:exact-optimal-strategy} and 
Theorem \ref{thm:value-viscosity}.
Let $u$ and $w$ be two such solutions of the PIDE--QVI \eqref{PIDE-QVI}. By symmetry, it suffices
to show that $u\leq w$.

When $t+\tau(a)=T$, an extra exercise at maturity is possible,
whereas any delay in exercising the amount $a$ rules out this possibility.
Consequently, the viscosity supersolution inequality involving
$(\mathcal Mw_*)_*$ does not, in general, imply the pointwise
inequality $w_*\geq\mathcal Mw_*$ required by the comparison
principle. Therefore, we compare  now $u$ at time
$t$ with $w_*$ at time $t-h$, so that
$t+\tau(a)\leq T$ implies $t-h+\tau(a)<T$.

\medskip
\noindent
\emph{A lower bound for $w_*$.}
For fixed $z$ and $a\in A(z)$, consider the function $G_a$ such that, for $q\in \mathcal{D}_0$, 
\[
    G_a(q):=a(x+y-K)
    +\mathbf 1_{\{t+\tau(a)<T\}}\,w_*(q^a)\quad \text{with}\quad q^a=(x,y,z+a,\tau(a),t).
\]
For fixed $z$, the function $G_a$ is lower
semicontinuous on $\mathcal D_0$.
This follows from the lower semicontinuity
of $w_*$ when $t+\tau(a)<T$, while the continuation
term vanishes locally when $t+\tau(a)>T$.
At $t+\tau(a)=T$, lower semicontinuity follows
from the non-negativity of $w_*$.

Moreover, by the definition of $\mathcal M$,
\[
G_a(q)\leq(\mathcal Mw_*)(q).
\]
Since $(\mathcal Mw_*)_*$ is the largest lower
semicontinuous function dominated by $\mathcal Mw_*$,
we have
\[
    G_a(q)\leq(\mathcal Mw_*)_*(q).
\]

Let $q\in\mathcal D_0$ with $t<T$ and let $q_n$ minimise
\[
q'\longmapsto w_*(q')+\frac n2|q'-q|^2
\]
over $\mathcal D_0$. Then, it holds that 
\[
    w_*(q_n)+\frac n2|q_n-q|^2\leq w_*(q).
\]
As \(w_*(q_n)\geq0\), we have $
w_*(q)-w_*(q_n)\leq w_*(q)$ implying that 
\[
0\leq |q_n-q|^2\leq\frac{2w_*(q)}{n}.
\]
Hence $q_n\to q$ as $n\to\infty$. Moreover, $w_*(q_n)\leq w_*(q)$, which,
together with lower semicontinuity, gives
$w_*(q_n)\to w_*(q)$.

By the minimising property of $q_n$, we have
\[
    w_*(q')\geq w_*(q_n)+\frac n2|q_n-q|^2
    -\frac n2|q'-q|^2
\]
for every $q'\in\mathcal D_0$ with the same $z$.
Define the smooth test function
\[
    \psi_n(q'):= w_*(q_n)+\frac n2|q_n-q|^2-\frac n2|q'-q|^2-|q'-q_n|^2.
\]
Then
\[
    w_*(q')-\psi_n(q')\geq |q'-q_n|^2,
\]
with equality at $q'=q_n$. Hence $w_*-\psi_n$
attains a strict minimum at $q_n$.
Moreover, since $q_n\to q$ and $t<T$, the time
component of $q_n$ is strictly less than $T$
for sufficiently large $n$.
Thus $\psi_n$ is a smooth test function to which
the viscosity supersolution inequality can be
applied at $q_n$, yielding in particular
\[
    w_*(q_n)-(\mathcal Mw_*)_*(q_n)\geq0.
\]
Combining this with $G_a\leq(\mathcal Mw_*)_*$,
we obtain
\[
    w_*(q_n)\geq(\mathcal Mw_*)_*(q_n)
    \geq G_a(q_n).
\]
Passing to the limit and using the lower semicontinuity
of $G_a$, we get
\begin{equation}\label{eq:strict-horizon-obstacle}
    w_*(q)\geq a(x+y-K)
    +\mathbf 1_{\{t+\tau(a)<T\}}\,w_*(q^a),
    \qquad q\in\mathcal D_0,\quad t<T,
    \quad a\in A(z).
\end{equation}

Next, let
\[
    F(q):=e^{-r\gamma}\varphi(z)\,
    \mathbb E_{x,y,t}\!
    \left[(X_{t+\gamma}+Y_{t+\gamma}-K)^+\right]
\]
be the value of exercising $\varphi(z)$ units at time
$t+\gamma$ if the exercise payoff is positive, and not
exercising otherwise.

On $\mathcal D_0$ with $t<T$, taking $a=\varphi(z)$
in \eqref{eq:strict-horizon-obstacle} whenever some exercise
 capacity remains and using the non-negativity of $w_*$,
we obtain
\[
    w_*(q)\geq\varphi(z)(x+y-K)^+=F(q).
\]
On $\partial_M$, this inequality follows directly from
$F=0$ and the non-negativity of $w_*$, while on
$\partial_T$ the prescribed boundary condition gives
$w_*=w=F$.

For fixed $z$, continuity of $F$ follows from the explicit
representations of $X$ and $Y$ and the moment estimate
\eqref{assum:linear}. Moreover, by the Markov property
and the tower property of conditional expectations,
\[
    F(q)=\mathbb E_{x,y,t}\!\left[
    e^{-r\varsigma}F(X_{t+\varsigma},Y_{t+\varsigma},z,\gamma-\varsigma,t+\varsigma)
    \right],\qquad 0<\varsigma\leq\gamma.
\]
Hence, arguing as in Theorem~\ref{thm:value-viscosity},
$F$ solves the linear PIDE on
$\mathcal D_+\setminus\partial_T$.
Since $w_*$ is a viscosity supersolution of the same PIDE
and $F\leq w_*$ on the relevant boundaries, the linear
comparison argument of
Theorem~\ref{thm:comparison-pide-qvi} yields
\begin{equation}\label{eq:one-exercise-lower}
    F(q)\leq w_*(q),\qquad q\in\mathcal D.
\end{equation}
Having established this lower bound, we now turn
to the comparison of $u$ and $w$ for $t>0$.

\medskip
\noindent
\emph{Comparison for $t>0$.}
Since the drift of $X$ depends explicitly on time through
$\mu$, a time translation alone does not preserve the
differential operator. We therefore introduce a spatial
translation that compensates for this time dependence.

Let $b$ solve
\[
    b'(t)=\alpha(\mu(t)-b(t)),
    \qquad b(T)=\max_{t\in[0,T]}\mu(t).
\]
By variation of constants,
\[
    b(t)-b(T)
    =\alpha\int_t^T e^{\alpha(\varsigma-t)}
    \bigl(b(T)-\mu(\varsigma)\bigr)\,d\varsigma\geq0.
\]
Thus $b(t)\geq b(T)\geq\mu(t)$, and consequently
$b'(t)\leq0$, so that $b$ is non-increasing.

Subtracting $b$ from the process $X$ removes the explicit
time dependence of its drift, since
\[
    \alpha(\mu(t)-X_t)-b'(t)
    =-\alpha(X_t-b(t)).
\]
The pair $(X-b,Y)$ is therefore time homogeneous.

For $0<h<T$, let
\[
    \mathcal D_h:=\mathcal D\cap\{t>h\}.
\]
For $q\in\mathcal D_h$, define
\begin{equation}\label{eq:shift}
    W_h(q):=w_*(q_h)+\frac{h}{t-h}\quad \text{with}\quad q_h=(x+b(t-h)-b(t),y,z,\gamma,t-h).
\end{equation}
For $t>h$ and $t+\gamma>T$, set $W_h(q)=0$.

For every $q\in\mathcal D_h$, we have
\[
    t-h+\gamma\leq T-h<T,
\]
so that $q_h$ lies strictly before the terminal boundary $\partial_T$.
Moreover,
for any smooth test function
$\psi$, setting $\psi_h(q):=\psi(q_h)$ gives
\[
    (-\partial_t-\mathcal L)\psi_h(q)
    =
    \bigl[(-\partial_t-\mathcal L)\psi\bigr](q_h).
\]
Thus, by transporting test functions through this
transformation, the function $q\mapsto w_*(q_h)$
satisfies the differential supersolution inequalities.

Moreover, the additional term in \eqref{eq:shift}
satisfies
\[
    (-\partial_t-\mathcal L)\frac{h}{t-h}
    =\frac{h}{(t-h)^2}+\frac{rh}{t-h}\geq0.
\]
Consequently, $W_h$ also satisfies the differential
supersolution inequalities on $\mathcal D_h$ away from
the contractual boundaries.

We next verify the obstacle inequality for $W_h$.
Fix $q\in\mathcal D_h\cap\mathcal D_0$ and $a\in A(z)$.
Since $b(t-h)\geq b(t)$ and $a\geq0$,
\[
    a(x+b(t-h)-b(t)+y-K)
    \geq a(x+y-K).
\]

If $t+\tau(a)\leq T$, then $t-h+\tau(a)<T$.
Applying \eqref{eq:strict-horizon-obstacle} at $q_h$
therefore gives
\[
    w_*(q_h)\geq a(x+y-K)+w_*((q_h)^a).
\]
Since exercising changes only $z$ and $\gamma$, we have
$(q_h)^a=(q^a)_h$. Moreover, the time component is the
same at $q$ and $q^a$. Adding $h/(t-h)$ to both sides
thus yields
\[
\begin{aligned}
    W_h(q)
    &\geq a(x+y-K)+w_*((q^a)_h)+\frac{h}{t-h}\\
    &=a(x+y-K)+W_h(q^a).
\end{aligned}
\]
The inequality above also holds for the case $t+\tau(a)>T$ as $W_h(q^a)=0$.
Thus, 
\begin{equation}\label{eq:shift-obstacle}
    W_h(q)\geq a(x+y-K)+W_h(q^a),
    \qquad q\in\mathcal D_h\cap\mathcal D_0,
    \quad a\in A(z).
\end{equation}
Taking the supremum over $a\in A(z)$ gives
$W_h\geq\mathcal MW_h$ on
$\mathcal D_h\cap\mathcal D_0$.

It remains to compare $W_h$ with $u$ on $\partial_T\cup\partial_M$. Consider first
$q\in\mathcal D_h\cap\partial_T$,
we have
\[
    Y_{t-h+\gamma}^{t-h,y}=Y_{t+\gamma}^{t,y}
\]
and, for $x_h:=x+b(t-h)-b(t)$,
\[
    X_{t-h+\gamma}^{t-h,x_h}-b(t-h+\gamma)
    =X_{t+\gamma}^{t,x}-b(t+\gamma).
\]
Since $b$ is non-increasing, it follows that
\[
    X_{t-h+\gamma}^{t-h,x_h}
    =X_{t+\gamma}^{t,x}
      +b(t-h+\gamma)-b(t+\gamma) \geq X_{t+\gamma}^{t,x}.
\]
The exercise payoff is non-decreasing in the price,
and the waiting time $\gamma$ is the same at $q_h$
and $q$. Hence $F(q_h)\geq F(q)$.
Using \eqref{eq:one-exercise-lower} and the prescribed
terminal boundary condition for $u$, we obtain
\[
    W_h(q)\geq w_*(q_h)\geq F(q_h)\geq F(q)=u(q),
    \qquad q\in\mathcal D_h\cap\partial_T.
\]
On $\partial_M$, the non-negativity of $W_h$ gives
$u=0\leq W_h$, while beyond maturity both functions
are zero.

For fixed $z$, $W_h$ is lower semicontinuous on
$\mathcal D_h$. The restriction to $t>h$ introduces
an additional boundary at $t=h$, on which no boundary
condition is prescribed. The term $h/(t-h)$ in
\eqref{eq:shift} prevents the maximisers used in the
comparison proof from approaching this boundary.

Indeed, let $B$ be the penalisation function used in
the proof of Theorem~\ref{thm:comparison-pide-qvi}.
By the linear growth of $u$ and the growth of $B$,
for every $\varepsilon>0$ there exists a finite constant
$C$ such that
\[
    u(q)-2\varepsilon B(q)\leq C.
\]
Since $w_*\geq0$, it follows that
\[
    \Delta_\varepsilon(q)=u(q)-W_h(q)-2\varepsilon B(q)\leq C-\frac{h}{t-h}.
\]
For fixed $h>0$, the right-hand side tends to $-\infty$
as $t\downarrow h$. Hence any maximising sequence of
$\Delta_\varepsilon$ for fixed $z$ remains bounded away
from $t=h$. Therefore, together with the differential supersolution inequalities,
the obstacle inequality \eqref{eq:shift-obstacle} and
the boundary inequalities established above, this allows
the comparison argument of
Theorem~\ref{thm:comparison-pide-qvi} to be carried out
on $\mathcal D_h$, yielding $u\leq W_h$.

Now fix $q\in\mathcal D$ with $t>0$.
For sufficiently small $h>0$, we have $q\in\mathcal D_h$
and therefore
\[
    u(q)\leq w_*(q_h)+\frac{h}{t-h}
    \leq w(q_h)+\frac{h}{t-h}.
\]
By continuity of $b$, we have $q_h\to q$ as $h\downarrow0$.
Moreover, $h/(t-h)\to0$.
Using the upper semicontinuity of $w$, we conclude that
\begin{equation}\label{eq:positive-time-equality}
    u(q)\leq\limsup_{h\downarrow0}w(q_h)
    \leq w(q),
    \qquad q\in\mathcal D,\quad t>0.
\end{equation}

\emph{Comparison at $t=0$.}
Suppose, for contradiction, that $u(\bar q)>w(\bar q)$
for some $\bar q\in\mathcal D$ with $\bar t=0$.
Since exercising leaves $t$ unchanged, the argument
in the proof of Lemma~\ref{lem:inactive-obstacle}
yields a point $\hat q\in\mathcal D\setminus\partial_T$
with $\hat t=0$ and $u(\hat q)>w(\hat q)$ such that
\[
    \hat\gamma>0
    \qquad\text{or}\qquad
    u(\hat q)>(\mathcal Mu)(\hat q).
\]

Let $q_n$ maximise
\[
    u(q)-\frac n2|q-\hat q|^2
\]
over $\mathcal D$ if $\hat\gamma>0$, and over
$\mathcal D_0$ if $\hat\gamma=0$.
The existence of such a maximiser follows from the upper
semicontinuity and linear growth of $u$. Set $c_n:=u(q_n)-\frac n2|q_n-\hat q|^2$ and
evaluating at $\hat q$ gives
$c_n\geq u(\hat q)$, and consequently
\[
    \frac n2|q_n-\hat q|^2
    \leq u(q_n)-u(\hat q).
\]
By the linear growth of $u$, this implies that
$q_n\to\hat q$.

Since $w(\hat q)<u(\hat q)\leq c_n$, upper
semicontinuity of $w$ implies that, for sufficiently
large $n$, there exists $\delta>0$ such that
\[
    w(q)\leq c_n-\delta
\]
for all $q$ in a neighbourhood of $q_n$. If $\hat\gamma=0$, upper semicontinuity of
$\mathcal Mu$ and the strict inequality at $\hat q$
give, for sufficiently large $n$,
\[
    (\mathcal Mu)(q_n)<u(\hat q)
    \leq c_n\leq u(q_n).
\]
If $\hat\gamma>0$, then $q_n$ also has positive
waiting time for sufficiently large $n$. Fix such an $n$ and for any $\zeta>0$, define
\[
    \psi_\zeta(q):=c_n+\frac n2|q-\hat q|^2
    +|q-q_n|^2-\zeta t.
\]
Since the time component of $q_n$ is zero,
we have $\psi_{\zeta}(q_n)=u(q_n)$.

For $t=0$, the definition of $c_n$ gives
\[
    \psi_\zeta(q)-u(q)\geq |q-q_n|^2.
\]
For $q$ sufficiently close to $q_n$ with
$0<t<\delta/\zeta$, and using the inequality
\eqref{eq:positive-time-equality}  for $t>0$ gives
\[
    u(q)\leq w(q)\leq c_n-\delta
    <c_n-\zeta t\leq\psi_\zeta(q).
\]
Thus, for every $\zeta>0$, the function $u-\psi_\zeta$
attains a strict local maximum at $q_n$.

Since either the waiting time $\gamma_n$ of $q_n$ is positive
or $u(q_n)>(\mathcal Mu)(q_n)$, the differential
subsolution inequality applies at $q_n$.

The term $-\zeta t$ does not affect the derivatives of
$\psi_\zeta$ with respect to the state variables.
Moreover, since the time component of $q_n$ is zero
and jumps leave time unchanged, it does not affect
the discounting or nonlocal terms evaluated at $q_n$.
The only term depending on $\zeta$ is therefore
\[
    -\partial_t\psi_\zeta(q_n)=\zeta.
\]
Consequently, in the local formulation, the differential
subsolution inequality takes the form
\[
    \zeta+C_n\leq0,
\]
where $C_n$ is independent of $\zeta$.
Since this inequality holds for every $\zeta>0$, letting
$\zeta\to\infty$ yields a contradiction.

Thus $u\leq w$ also at $t=0$ and, consequently, on
the whole domain $\mathcal D$. Interchanging $u$ and $w$
gives the reverse inequality, which completes the proof.
}
\end{proof}

	\section{Evaluation of the swing option value}
	\label{sec:semi-closed-chebyshev}
Devising a stable and convergent finite difference scheme for the coupled PIDE--QVI problem \eqref{PIDE-QVI} is beyond the scope of the present paper and will be investigated separately, in the companion paper. In this section, rather than relying on the PIDE--QVI formulation, we evaluate the option value through the dynamic programming representation of the problem \eqref{eq:value} by approximating the conditional expectations using the dynamic Chebyshev method; see \cite{cheb}. This approach has been successfully applied to optimal stopping problems such as American option pricing and is particularly convenient for dynamic programming, since it provides an explicit approximation of the value function over the state space at every backward time step. In the numerical experiments, the seasonality function is taken to be constant and the jump sizes are assumed to have a Kou double-exponential density 
\begin{equation*} \label{eq:sc-kou} 
	f(\xi) = \hat p\eta_1e^{-\eta_1\xi}\mathbf 1_{\{\xi\geq0\}} + (1-\hat p)\eta_2e^{\eta_2\xi}\mathbf 1_{\{\xi<0\}},
\end{equation*} 
where $\hat p\in [0,1]$ is the probability that a jump is positive and $\eta_1, \eta_2>0$ are the decay rates of the positive and negative jumps, respectively.

For a measurable function $F$ and $h>0$, denote the corresponding transition operator by
\begin{equation}
	\label{eq:sc-P}
	\left(
	P_{h}F
	\right)(x,y)
	:=
	\mathbb E_{x,y,t}
	\left[
	F(X_{t+h},Y_{t+h})
	\right].
\end{equation}
Thus, for $\gamma>0$ such that $t+\gamma\leq T$,
\begin{equation*}
	\label{eq:sc-gamma}
	v(x,y,z,\gamma,t)
	=
	e^{-r\gamma}
	\left(
	P_{\gamma}
	v(\cdot,\cdot,z,0,t+\gamma)
	\right)(x,y),
\end{equation*}
whereas
\begin{equation*}
	v(x,y,z,\gamma,t)=0,
	\qquad
	t+\gamma>T.
\end{equation*}
First, we discretise the temporal domain 
\[
0=t_0<t_1<\cdots<t_N=T,
\qquad
\Delta t=\frac{T}{N},
\]
and the cumulative volume $z_\ell=\ell\Delta z,\, \ell=0,1,\ldots,N_z,$
with $\Delta z = \frac{M}{N_z}$. \textcolor{black}{We choose $\Delta z$ such that $\underline L$ and $\overline L$ are integer multiples of $\Delta z$.}
The exercise amounts are discretised similarly as \textcolor{black}{$a_m=m\Delta z$} for an integer $m$
and
\begin{equation*}
	\label{eq:sc-actions}
	A_{\Delta z}(z_\ell)
	=
	\left\{
	a_m:
	\underline L
	\leq
	a_m
	\leq
	\min(\overline L,M-z_\ell)
	\right\}.
\end{equation*}

Denote, for $n=0,1,\cdots,N$ and $\ell=0,1,\cdots,N_z$,
\[
\begin{gathered}
V_n^\ell(x,y)\approx v(x,y,z_\ell,0,t_n) \quad\text{and}\\
V_{n,m}^{\ell+m}(x,y)=v(x,y,z_\ell+a_m,0,t_n+\tau(a_m)),\quad \textcolor{black}{t_n+\tau(a_m)\leq T},
\end{gathered}
\]
with the terminal condition
\begin{equation*}
	\label{eq:sc-terminal}
	V_N^\ell(x,y)
	=
	\varphi(z_\ell)(x+y-K)^+,
\end{equation*}
where $\varphi$ is defined in \eqref{eq:phi}.
{\color{black}
When $t_n+\tau(a_m)>T$, the continuation term is taken to be zero.
}

At time $t_n$, the value associated with waiting until the next decision time is
\begin{equation*}
	\label{eq:sc-wait}
	C_{n}^\ell(x,y)
	=
	e^{-r\Delta t}
	\left(
	P_{\Delta t}
	V_{n+1}^\ell
	\right)(x,y).
\end{equation*}
For an admissible amount $a_m$, the value of exercising immediately at time $t_n$ is
\begin{equation*}
	\label{eq:sc-exercise}
	E_{n,m}^\ell(x,y)
	=
	a_m(x+y-K) +\mathbf 1_{\{t_n+\tau(a_m)\leq T\}}
	e^{-r\tau(a_m)}
	P_{\tau(a_m)}V_{n,m}^{\ell+m}(x,y).
\end{equation*}
Then, the backward recursion is therefore
\begin{equation}
	\label{eq:sc-recursion}
	V_n^\ell(x,y)
	=
	\max
	\left\{0,\, C_n^\ell(x,y),\,\max_{a_m\in A_{\Delta z}(z_\ell)}E_{n,m}^\ell(x,y)
	\right\}.
\end{equation}
In the case where $ t_n+\tau(a_m)\in]t_k,t_{k+1}[$, a linear interpolation is employed 
\begin{equation*}
	\label{eq:sc-timeinterp}
	V_{n,m}^{\ell+m}(x,y)\approx (1-\vartheta)V_k^{\ell+m}(x,y)+\vartheta V_{k+1}^{\ell+m}(x,y),\, \text{ with }  \vartheta =\frac{t_n+\tau(a_m)-t_k}{t_{k+1}-t_k}.
\end{equation*}
For every fixed pair $(t_n,z_\ell)$, the two-dimensional function $ (x,y)\longmapsto V_n^\ell(x,y)$ will be expressed by a Chebyshev expansion. The truncated $x$- and $y$-domains are first partitioned into $m_1+1$ and $m_2+1$ uniform nodes, respectively, 
\[ 
x_{\min} = x_0 < x_1 < \cdots < x_{m_1} = x_{\max} \quad \text{and}\quad y_{\min} = y_0 < y_1 < \cdots < y_{m_2} = y_{\max}. 
\] 
On each interval $[x_i,x_{i+1}]$, $d+1$ Chebyshev--Lobatto nodes are introduced 
\begin{equation*} 
	x_{i,p} = \frac{x_i+x_{i+1}}{2} + \frac{x_{i+1}-x_i}{2} \cos \left( \frac{p\pi}{d} \right), \qquad p=0,1,\ldots,d, 
\end{equation*} 
and analogously, on $[y_j,y_{j+1}]$, \begin{equation*} 
	y_{j,q} = \frac{y_j+y_{j+1}}{2} + \frac{y_{j+1}-y_j}{2} \cos \left( \frac{q\pi}{d} \right), \qquad q=0,1,\ldots,d. 
\end{equation*} 
The values $(x_{i,p},y_{j,q})$ are mapped onto $[-1,1]^2$ using the transformations 
\[ 
\widehat x_i(x) = \frac{ 2x-x_i-x_{i+1} }{ x_{i+1}-x_i } \quad \text{and} \quad \widehat y_j(y) = \frac{ 2y-y_j-y_{j+1} }{ y_{j+1}-y_j }. 
\]
Let $T_\rho$ denote the Chebyshev polynomial of the first kind of degree $\rho$. For $(x,y)$ in the cell $[x_i,x_{i+1}]\times[y_j,y_{j+1}]$, $V_n^\ell$ is replaced by the following Chebyshev expansion
\begin{equation}
	\label{eq:dc-interp}
	V_n^\ell(x,y)\approx\sum_{\rho,\nu=0}^{d}c_{\rho\nu}^{\,n,\ell,i,j}\,
	T_\rho\big(\widehat x_i(x)\big)\,T_\nu\big(\widehat y_j(y)\big),
\end{equation}
with
\begin{equation}
	\label{eq:dc-coeff}
	c_{\rho\nu}^{\,n,\ell,i,j}=\frac{\beta_\rho\beta_\nu}{d^2}\sum_{p,q=0}^{d}w_pw_q\,
	V_n^\ell(x_{i,p},y_{j,q})\cos\frac{\rho p\pi}{d}\cos\frac{\nu q\pi}{d},
\end{equation}
where $\beta_\rho=1$ if $\rho\in\{0,d\}$ and $\beta_\rho=2$ otherwise, and
$w_p=\tfrac12$ if $p\in\{0,d\}$ and $w_p=1$ otherwise. Since $X$ and $Y$ are
independent,
\begin{equation}
	\label{eq:dc-transition}
	(P_hV_n^\ell)(x,y)\approx\sum_{i=0}^{m_1-1}\sum_{j=0}^{m_2-1}\sum_{\rho,\nu=0}^{d}
	c_{\rho\nu}^{\,n,\ell,i,j}\,\Gamma_{i,\rho}^X(h;x)\,\Gamma_{j,\nu}^Y(h;y),
\end{equation}
where
\begin{align}
	\Gamma_{i,\rho}^X(h;x)&=\mathbb E\big[T_\rho(\widehat x_i(X_h))\mathbf 1_{[x_i,x_{i+1}]}(X_h)\mid X_0=x\big],
	\label{eq:dc-gamma-x}\\
	\Gamma_{j,\nu}^Y(h;y)&=\mathbb E\big[T_\nu(\widehat y_j(Y_h))\mathbf 1_{[y_j,y_{j+1}[}(Y_h)\mid Y_0=y\big].
	\label{eq:dc-gamma-y}
\end{align}
In our case, $h$ is either $\Delta t$ or $\tau(a_m)$ for $a_m\in A_{\Delta z}$. The quantities $ \Gamma^X(h;x)$ and $\Gamma^Y(h;y)$ depend on the price dynamics and on the Chebyshev representation, but not on the
time index $n$ nor on  the cumulative volume state $z_\ell$.
Thus, these quantities can be computed once and subsequently reused throughout the whole computation process, which is summarised in Algorithm \ref{alg:dynamic-chebyshev-swing}.

For the $X$ factor, conditional on $X_0=x$, the variable $X_{h}$ is Gaussian with mean and variance
\[
m_h(x)=\mu+(x-\mu)e^{-\alpha h},
\qquad
\sigma_h^2=\frac{\sigma^2}{2\alpha}\left(1-e^{-2\alpha h}\right).
\]
Let $\bar x_i$ and $\delta_i^x$ denote the centre and the half-width of $[x_i,x_{i+1}]$. The change of variables $x'=\bar x_i+\delta_i^x\zeta$ turns \eqref{eq:dc-gamma-x} into an integral over $[-1,1]$, which we approximate with a Gauss--Legendre rule $\{(\zeta_\kappa,\omega_\kappa)\}_{\kappa=1}^{Q_X}$:
\begin{equation}
	\label{eq:dc-gamma-x-gl}
	\Gamma_{i,\rho}^X(h;x)
	\approx\frac{\delta_i^x}{\sigma_h\sqrt{2\pi}}\sum_{\kappa=1}^{Q_X}\omega_\kappa\,T_\rho(\zeta_\kappa)
	\exp\left(-\frac{\bigl(\bar x_i+\delta_i^x\zeta_\kappa-m_h(x)\bigr)^2}{2\sigma_h^2}\right).
\end{equation}

For the $Y$ factor, conditional on $Y_0=y$, we have
\[
Y_{h}=\widetilde y+Z_h,
\qquad
\widetilde y=e^{-\beta h}y,
\qquad
Z_h=\int_0^{h}e^{-\beta(h-s)}J_s\,dN_{\lambda,s},
\]
where the characteristic function of $Z_h$ is
\begin{equation}
	\label{eq:dc-y-innovation-cf}
	\psi_h(u):=\mathbb E\bigl[e^{iuZ_h}\bigr]
	=\exp\left\{
	\frac{\lambda \hat p}{\beta}\log\left(\frac{\eta_1-iue^{-\beta h}}{\eta_1-iu}\right)
	+\frac{\lambda(1-\hat p)}{\beta}\log\left(\frac{\eta_2+iue^{-\beta h}}{\eta_2+iu}\right)
	\right\}.
\end{equation}
Let $\bar y_j$ and $\delta_j^y$ denote the centre and the half-width of $[y_j,y_{j+1}]$. Separating the event of no jump in $]t,t+h]$, which has probability $e^{-\lambda h}$, and applying Parseval's identity to the remaining part of the law gives
\begin{equation}
	\label{eq:dc-gamma-y-fourier}
	\Gamma_{j,\nu}^Y(h;y)
	=e^{-\lambda h}\,T_\nu\bigl(\widehat y_j(\widetilde y)\bigr)\mathbf 1_{[y_j,y_{j+1}[}(\widetilde y)
	+\frac{\delta_j^y}{\pi}\int_0^\infty
	\operatorname{Re}\Bigl[e^{iu(\widetilde y-\bar y_j)}\,G_\nu(u\delta_j^y)\,\bigl(\psi_h(u)-e^{-\lambda h}\bigr)\Bigr]\,du,
\end{equation}
where $G_\nu(\theta):=\int_{-1}^{1}e^{-i\theta\zeta}\,T_\nu(\zeta)\,d\zeta$. In the numerical experiments, the integration domain will be truncated to the interval $[0,U]$ and the trapezoidal rule will be employed, see Table \ref{tab:dc-parameters}.
	
%

	\begin{algorithm}[h!]
		\caption{Dynamic Chebyshev approximation}
		\label{alg:dynamic-chebyshev-swing}
		\begin{algorithmic}[1]
			
			\State \textcolor{black}{At the Chebyshev--Lobatto nodes $(x_{i,p},y_{j,q})$}, precompute the quantities $\Gamma^X(h;x)$ and $\Gamma^Y(h;y)$  for $h = \Delta t$ and $\tau(a_m)$ for $a_m\in A_{\Delta z}$.
			
			\State Initialise, for all $\ell=0,1,\ldots,N_z$,
			\[
			V_N^\ell(\textcolor{black}{x_{i,p},y_{j,q}})
			=
			\varphi(z_\ell)(\textcolor{black}{x_{i,p}+y_{j,q}}-K)^+.
			\]
			
			\For{$n=N-1,\ldots,1,0$}
			\For{ $\ell= N_z,\ldots,1,0$}
			
			\State
			\[
			C_n^\ell(x,y)
			=
			e^{-r\Delta t}
			P_{\Delta t}(V_{n+1}^\ell(x,y)).
			\]
			
			\For{$a_m\in A_{\Delta z}(z_\ell)$}
			\State
			\[
			E_{n,m}^\ell(x,y)
			=
			a_m(x+y-K)
			+
			\textcolor{black}{\mathbf1_{\{t_n+\tau(a_m)\leq T\}}}e^{-r\tau(a_m)}
			P_{\tau(a_m)}
			\bigl(V_{n,m}^{\ell+m}(x,y)
			\bigr).
			\]
			\EndFor
			
			\State Update:
			\[
			V_n^\ell(x,y)
			=
			\max
			\left\{
			0,\,
			C_n^\ell(x,y),\,
			\max_{a_m\in A_{\Delta z}(z_\ell)}
			E_{n,m}^\ell(x,y)
			\right\}.
			\]
			
			\EndFor
			\EndFor
			
			\State \Return $V_0^0(x,y)$.
			
		\end{algorithmic}
	\end{algorithm}
	
	Now, we use the algorithm to price the option value. The numerical experiments are conducted using the model and contract parameters reported in Tables \ref{tab:model-parameters} and
	\ref{tab:contract-parameters}. The parameters of the dynamic Chebyshev
	approximation are summarised in Table~\ref{tab:dc-parameters}.
	
	\begin{table}[!h]
		\centering
		\caption{Parameters of the electricity price model.}
		\label{tab:model-parameters}
		\begin{tabular}{c c c c c c c c}
			\hline
			$\mu$ & $\alpha$ & $\sigma$ & $\beta$ & $\lambda$ & $\hat p$ & $\eta_1$ & $\eta_2$
			\\
			\hline
			$80$ & $10$ & $30$ & $120$ & $100$ & $0.5$ & $0.05$ & $0.06$
			\\
			\hline
		\end{tabular}
	\end{table}
	
	\begin{table}[!h]
		\centering
		\caption{Swing option contract parameters.}
		\label{tab:contract-parameters}
		\begin{tabular}{c c c c c c c}
			\hline
			$T$ & $r$ & $K$ & $\underline L$ & $\overline L$ & $M$
			\\
			\hline
			$60/365$&$0.03$&$90$&$2$&$6$&$12$\\
			\hline
		\end{tabular}
	\end{table}
		
	\begin{table}[!h]
		\centering
		\caption{Numerical parameters of the dynamic Chebyshev approximation.}
		\label{tab:dc-parameters}
		\begin{tabular}{l c c c}
			\hline
			Parameter & Symbol & Rule & Value\\
			\hline
			Volume step & $\Delta z$ & -- & $0.5$\\
			Polynomial degree & $d$ & -- & $4$\\
			Number of cells in $x$& $m_1$ & -- & $48$\\
			$x$-domain & $[x_{\min},x_{\max}]$ & $\mu\pm6\sigma/\sqrt{2\alpha}$ & $[39.75,\;120.25]$\\
			Number of cells in $y$ & $m_2$ & -- & $88$\\
			$y$-domain & $[y_{\min},y_{\max}]$ & $[-16/\eta_2,\;16/\eta_1]$ & $[-266.67,\;320]$\\
			Gauss--Legendre nodes for $\Gamma^X$ & $Q_X$ & -- & $32$\\
			Fourier truncation & $U$ & \textcolor{black}{--} & $83.33$\\
			Fourier step & $\Delta u$ & $2\pi/\bigl(y_{\max}-y_{\min}+30/\min(\eta_1,\eta_2)\bigr)$ & $5.3\times10^{-3}$\\
			\hline
		\end{tabular}
	\end{table}
	We consider two experiments with two different waiting time functions, denoted by cases 1 and 2, where the option value is computed using the Algorithm \ref{alg:dynamic-chebyshev-swing} for different refinement levels $N$ of $[0,T]$, see Tables \ref{table:result1} and \ref{table:result2}.
	\paragraph{Case 1: Polynomial waiting.}
	The waiting time is given by a
	polynomial function
	\[
	\tau_1(a)
	=
	\frac{1}{365}\bigl((a/6)^2+a\bigr).
	\]
	
	\paragraph{Case 2: Exponential waiting.}
	The waiting time is given by an exponential function with saturation
	\[
	\tau_2(a)
	=
	\frac{6}{365}\bigl(1-\exp(-\frac 12a)\bigr).
	\]
	\begin{table}[!h] \caption{Option values for different initial prices $(x,y)$ using the polynomial waiting time (case 1) under time step refinement.} \label{table:result1}
		\centering \begin{tabular}{|c|c|c|c|} \hline $N$ & $x=50,\ y=40$ & $x=70,\ y=5$ & $x=80,\ y=-40$ \\ 
			\hline 
			480 & 227.7702& 284.0502 	& 309.8795\\ 
			\hline 
			960 & 231.3702 	 	& 287.7067& 313.4677\\ 
			\hline 
			1920 & 233.1933 		& 289.5579 &315.2839\\ 
			\hline 
			3840 & 234.1025 		& 290.4830 &316.1924\\ 
			\hline 
			7680 & 234.5542 	 	& 290.9436&316.6455\\ 
			\hline 
		\end{tabular} 
	\end{table}
    \begin{figure}[!h]
        \centering
        \includegraphics[width=0.8\linewidth]{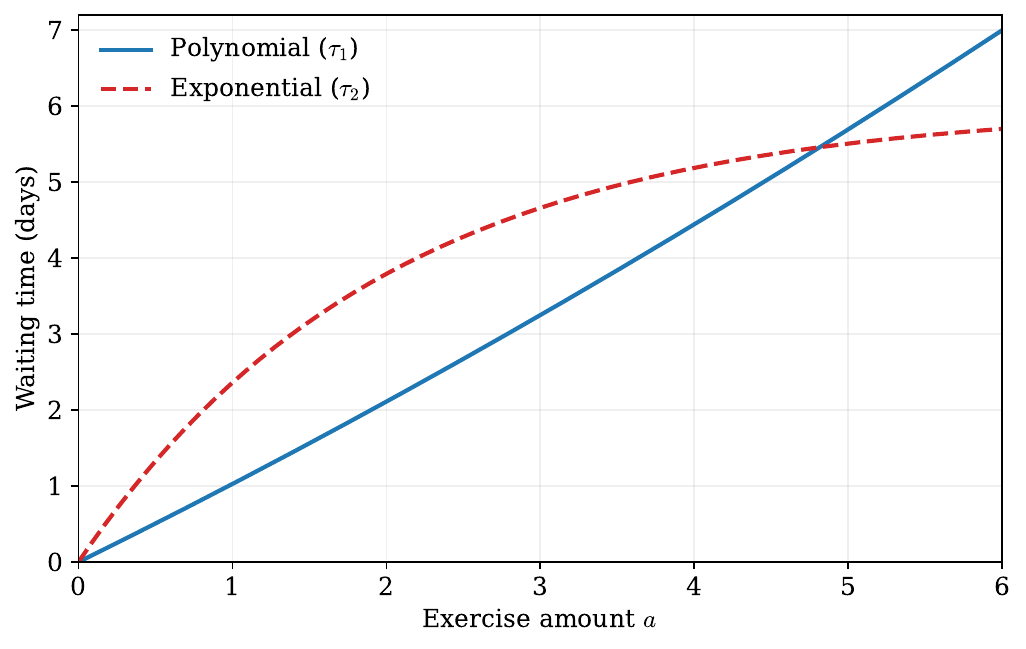}
        \caption{Polynomial and exponential waiting time functions.}
        \label{fig:waitingfunc}
    \end{figure}
	\begin{table}[!h] \caption{Option values for different initial prices $(x,y)$ using the exponential waiting time (case 2)  under time step refinement.}  \label{table:result2}
		\centering \begin{tabular}{|c|c|c|c|} \hline $N$ & $x=50,\ y=40$ & $x=70,\ y=5$ & $x=80,\ y=-40$ \\ 
			\hline 
			480 & 231.3049 &	288.4655 &	314.8109\\ 
			\hline 
			960 & 234.9588 	&292.1808 	&318.4607\\ 
			\hline 
			1920 & 236.8116 	&294.0625 	&320.3083\\ 
			\hline 
			3840 & 237.7355 	&295.0025 	&321.2320\\ 
			\hline 
			7680 & 238.1940 &	295.4698 	&321.6921\\ 
			\hline 
		\end{tabular} 
	\end{table}
    The numerical results in Tables \ref{table:result1} and \ref{table:result2} show that the exponential waiting time function yields a consistently higher option value. This can be explained by the different shapes of the two waiting time functions, see Figure \ref{fig:waitingfunc}. While the exponential function imposes longer waiting for small exercise amounts, its concavity makes buying additional amount less costly in terms of waiting time, thereby encouraging larger exercises. In contrast, the convexity of the polynomial function increasingly penalises larger exercise amounts. The higher option value obtained in the exponential waiting case indicates that the ability to exercise larger amounts while preserving relatively earlier access to subsequent exercise opportunities is more valuable than the flexibility associated with shorter waiting periods after small exercises.
    
    Aside from computing the option value, we examine how the waiting time affects the optimal exercise strategy. Particularly, we study the amount of electricity purchased and how the waiting time function shapes the exercise accordingly. Thus, we consider the following family of waiting time functions (linear, quadratic and cubic)
    \begin{equation}\label{eq:wait}
        \tau_i(a) = \frac{1}{365}\Bigl(2 + 4\bigl(\frac{a-2}{4}\bigr)^i\Bigr),\quad \text{ for } i\in \{1,2,3\}.
    \end{equation}

	For the experiment, we retain the same swing option contract parameters in Table \ref{tab:contract-parameters} and the underlying model parameters in Table \ref{tab:model-parameters}. Then, we use the results of Algorithm \ref{alg:dynamic-chebyshev-swing} to trace back the optimal exercise strategy where we compute the share of each optimal exercise amount of the total exercise decision for different waiting time functions \eqref{eq:wait} and also by varying the parameters $\beta$, $\lambda$ and $M$. 

    \begin{figure}[!h]
        \centering
        \includegraphics[width=1\linewidth]{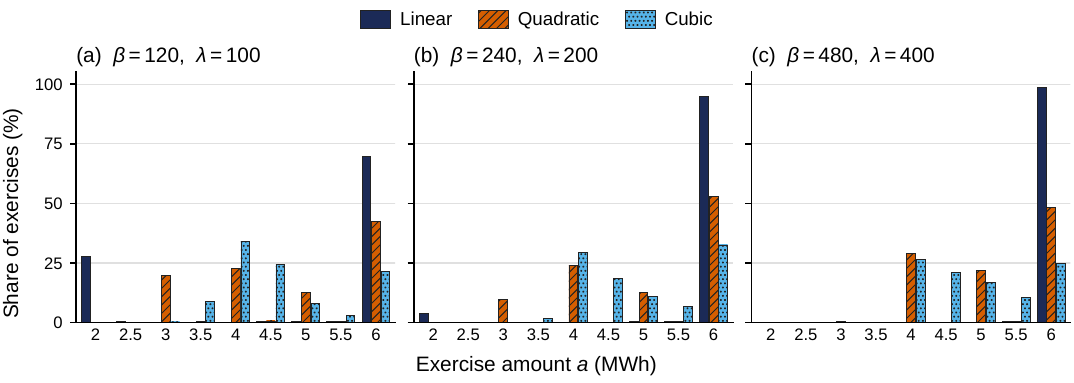}
        \caption{Share of each optimal exercise decision for linear, quadratic and cubic waiting time functions and with varying $\beta$ and $\lambda$ and a fixed $M=48$ for an initial price $(x,y)=(80.0,0.0)$.}
        \label{fig:share}
    \end{figure}
    The Figure \ref{fig:share} displays the percentage of usage of each
    optimal exercise amount for the linear, quadratic and cubic waiting
    time functions $\tau_i$, with varying spike parameters $\beta$
    and $\lambda$ and with a fixed $M=48$ and an initial price $(x,y)=(80.0,0.0)$.
    For the linear case, the exercise strategy has almost a bang-bang
    pattern, where around $70\%$ of the exercises are allocated to
    $a=\overline L$ and $30\%$ to $a=\underline L$ for
    $(\beta,\lambda)=(120,100)$. Meanwhile, for the quadratic and
    cubic waiting time functions, the majority of exercise decisions
    correspond to interior amounts
    $(\underline L<a<\overline L)$. Particularly, for the same
    parameters $(\beta,\lambda)$, the quadratic case has around $57\%$ of interior exercises,
    compared with $78\%$ for the cubic case. Moreover, these interior
    exercise amounts are not concentrated in a single amount, but are distributed
    across several quantities. For example, under the quadratic waiting
    time function, the amounts $3$, $4$ and $5$ MWh account for around
    $20\%$, $23\%$ and $13\%$ of the exercises, respectively.
    
    A similar behaviour is observed for the other spike parameters. For
    $(\beta,\lambda)=(240,200)$, the proportion of interior exercises
    is around $1\%$, $47\%$ and $67\%$ for the linear, quadratic and
    cubic cases, respectively, while for $(480,400)$, the corresponding
    proportions are around $1.5\%$, $52\%$ and $75\%$. Moreover, as $\beta$ and $\lambda$ increase, leading to shorter-lived and more frequent price jumps, the optimal exercise amounts tend to shift towards larger values, see Figure \ref{fig:share}. Indeed, more frequent positive jumps increase the likelihood of favourable price opportunities when the next exercise becomes possible. This reduces the benefit of choosing a smaller amount to shorten the waiting time, making larger purchases more attractive.

    Table \ref{tab:interior} presents the proportion of interior
    exercises for different values of the global volume constraint $M$.
    For the cubic waiting time function, this proportion increases from
    around $57\%$ to $80\%$ as $M$ increases from $24$ to $72$ for
    $(\beta,\lambda)=(120,100)$. Similarly, for $(480,400)$, it
    increases from $41.5\%$ to $75.8\%$. This indicates that a larger
    global volume makes intermediate exercises more attractive,
    as the holder has more opportunities to benefit from the shorter
    waiting times associated with smaller amounts.
\begin{table}[!h]
    \centering
    \caption{Proportion of interior exercises (\%) under the cubic
    waiting time function for different global volume $M$
    and spikes parameters $(\beta,\lambda)$.}
    \label{tab:interior}
    \begin{tabular}{rcc}
        \toprule
        & \multicolumn{2}{c}{$(\beta,\lambda)$} \\
        \cmidrule(lr){2-3}
        $M$ & $(120,100)$ & $(480,400)$ \\
        \midrule
        24 & 57.3 & 41.5 \\
        48 & 78.5 & 75.0 \\
        72 & 80.5 & 75.8 \\
        \bottomrule
    \end{tabular}
\end{table}

 Finally, to understand, at least intuitively, why the quadratic and cubic cases do not favour a bang-bang exercise pattern, we consider a swing option without a global constraint $M$. For any admissible exercise strategy $(t_i,a_i)_{i=1}^N$, we have 
 \[
    \sum_{i=1}^{N}a_i
    \leq T R^*+\overline L,
    \qquad
    R^*=\max_{a\in[\underline L,\overline L]}
    \frac{a}{\tau(a)}.
\]
 as  $a_i\leq R^*\tau(a_i)$, \textcolor{black}{$\sum_{i=1}^{N-1}\tau(a_i)\leq T$}, and $a_N\leq \overline L$. Now, let $a^*$ maximize $a/\tau(a)$ and by repeatedly exercising
$a^*$ at times $0,\tau(a^*),2\tau(a^*),\ldots$, the total
exercised volume is
\[
    a^*\left(1+\left\lfloor
    \frac{T}{\tau(a^*)}\right\rfloor\right)
    \geq T R^*.
\]
Thus, this strategy achieves the maximum total exercised volume
up to an error of at most $\overline L$, independently of $T$. In particular,
the maximum average exercised volume converges to $R^*$ as
$T\to\infty$. The ratio $a/\tau(a)$ therefore
represents the volume that can be exercised per unit of waiting
time in the long run.

If the maximizer $a^*$ lies in the interior of
$[\underline L,\overline L]$, it satisfies
\[
    \frac{d}{da}\left(\frac{a}{\tau(a)}\right)\mid_{a=a^*}=0
    \quad\Longleftrightarrow\quad
    a^*\tau'(a^*)=\tau(a^*).
\]

For the linear waiting time function, the ratio is constant, so \textcolor{black}{no exercise amount is favoured in terms of the long-run average exercised volume.} In contrast, for the quadratic
and cubic functions considered here, this ratio attains its
maximum at the interior amounts $a^*\approx 3.46$ and
$a^*\approx 3.82$, respectively.

The experiment illustrates that waiting time constraints influence the exercise strategy, especially the exercised amount. As shown in Figure \ref{fig:share}, a well chosen waiting time function can favour intermediate exercise amounts over the maximum admissible volume. This may discourage repeated large withdrawals while preserving the contractual volume limits.
	\section{Conclusions}
	In this paper, we investigated the existence of the optimal exercise strategy for swing options under the considered constraints settings using Snell envelope theory for \textcolor{black}{a Markovian jump-diffusion state process}. Afterwards, we derived the coupled PIDE--QVI system which the option value satisfies and \textcolor{black}{established its viscosity characterisation and comparison principle, and consequently proved uniqueness}. Finally, a numerical pricing approximation of the option value is devised using the dynamic Chebyshev method, complemented by an analysis of how waiting time constraints shape the optimal exercise decisions.
	
	A main topic for our future research is the numerical study of the coupled PIDE--QVI system in order to valuate the option, by using stable and efficient numerical schemes.
	\subsection*{Acknowledgement}
The authors acknowledge the support of the Research Foundation - Flanders (FWO)  under grant G0B5623N.
\subsection*{Declaration of generative AI use}
The original manuscript, including the mathematical derivations and proofs, was prepared by the authors. During its preparation, Microsoft Copilot was used to refine the wording. Following the
completion of the initial manuscript, Claude (Opus 5.5) was used to obtain feedback on the preprint, and ChatGPT (GPT-6.2) was
subsequently used to assess the resulting comments and
assist with revisions. These revisions were limited to local corrections and clarifications, without
substantially altering the original mathematical arguments, methodology or results, with the 
exception of the uniqueness proof for the viscosity solution of the PIDE–QVI (Theorem \ref{cor:uniqueness-pide-qvi}), for which ChatGPT
assisted in developing the mathematical argument. The authors
have reviewed and verified all revisions and take full
responsibility for the content of the manuscript.


	\bibliographystyle{plainnat}
	\bibliography{fileb}

@article{BenLatifa04072015,
author = {Ben Latifa, I. and Bonnans, J. F. and Mnif, M.},
title = {A General Optimal Multiple Stopping Problem with an Application to Swing Options},
journal = {Stochastic Analysis and Applications},
volume = {33},
number = {4},
pages = {715--739},
year = {2015},
publisher = {Taylor \& Francis},
doi = {10.1080/07362994.2015.1037592},


OPTURL = { 
    
        https://doi.org/10.1080/07362994.2015.1037592
    
    

},
OPTeprint = { 
    
        https://doi.org/10.1080/07362994.2015.1037592
    
    

}

}

@inproceedings{Karoui1981LesAP,
  title={Les Aspects Probabilistes Du Controle Stochastique},
  author={El Karoui, N. },
  year={1981},
  journal={Lecture Notes in Mathematics},
publisher={Springer Berlin Heidelberg},
pages={73-238},
ISSN={0075-8434},
DOI={10.1007/bfb0097499},
  OPTurl={https://api.semanticscholar.org/CorpusID:117454231}
}

@article{reSwing,
title = {Numerical methods for solving {PIDE}s arising in swing option pricing under a two-factor mean-reverting model with jumps},
journal = {Applied Numerical Mathematics},
volume = {227},
pages = {204-231},
year = {2026},
OPTissn = {0168-9274},
doi = {10.1016/j.apnum.2026.05.004},
OPTurl = {https://www.sciencedirect.com/science/article/pii/S0168927426000991},
author = {Regragui, M. and  {in ’t Hout}, K. J. and Vanmaele, M. and Benth, F. E.},
}

@article{article,
author = {d'Halluin, Y. and Forsyth, Peter and Labahn, George},
year = {2006},
month = {07},
pages = {315-345},
title = {A Semi-Lagrangian Approach for American Asian Options under Jump Diffusion},
volume = {27},
journal = {SIAM Journal on Scientific Computing},
doi = {10.1137/030602630}
}

@article{KobylanskiQuenez2012,
  author  = {Kobylanski, M. and Quenez, M.-C.},
  title   = {Optimal stopping time problem in a general framework},
  journal = {Electronic Journal of Probability},
  volume  = {17},
  number  = {72},
  pages   = {1--28},
  year    = {2012},
  doi     = {10.1214/EJP.v17-2262}
}

@book{AliprantisBorder2006,
  author    = {Aliprantis, C. D. and Border, K. C.},
  title     = {Infinite Dimensional Analysis: A Hitchhiker's Guide},
  edition   = {3rd},
  publisher = {Springer},
  year      = {2006}
}

@article{Pham1998,
  author  = {Pham, H.},
  title   = {Optimal Stopping of Controlled Jump Diffusion Processes: A Viscosity Solution Approach},
  journal = {Journal of Mathematical Systems, Estimation, and Control},
  volume  = {8},
  number  = {1},
  pages   = {1--27},
  year    = {1998}
}

@article{BassanCeci2002,
  author  = {Bassan, B. and Ceci, C.},
  title   = {Regularity of the value function and viscosity solutions in optimal stopping problems for general {M}arkov processes},
  journal = {Stochastics and Stochastics Reports},
  volume  = {74},
  number  = {3--4},
  pages   = {633--649},
  year    = {2002},
  doi = {10.1080/1045112021000015331}
}

@article{UserGuide,
title = "User{\textquoteright}s guide to viscosity solutions of second order partial differential equations",
author = "Crandall, M. G. and Ishii, H. and Lions, P.-L.",
year = "1992",
doi = "10.1090/S0273-0979-1992-00266-5",
language = "English",
volume = "27",
pages = "1--67",
journal = "Bulletin of the American Mathematical Society",
issn = "0273-0979",
publisher = "American Mathematical Society",
number = "1",
}

@article{CALVOGARRIDO2016,
title = {Pricing swing options in electricity markets with two stochastic factors using a partial differential equation approach},
author = {Calvo-Garrido, M.~C. and Ehrhardt, M. and V{\'a}zquez, C.},
journal = {Journal of Computational Finance},
volume = {20},
pages = {1--27},
year = {2016},
doi={10.21314/JCF.2016.317}
}

@article{CALVOGARRIDO201977,
title = {Jump-diffusion models with two stochastic factors for pricing swing options in electricity markets with partial-integro differential equations},
journal = {Applied Numerical Mathematics},
volume = {139},
pages = {77--92},
year = {2019},
OPTissn = {0168-9274},
doi={10.1016/j.apnum.2019.01.001},
opturl = {https://doi.org/10.1016/j.apnum.2019.01.001},
OPTurl = {https://www.sciencedirect.com/science/article/pii/S0168927419300030},
author = {Calvo-Garrido, M.~C. and Ehrhardt, M. and V{\'a}zquez, C.}
}

@article{CarmonaTouzi2008,
  author  = {Carmona, R. and Touzi, N.},
  title   = {Optimal Multiple Stopping and Valuation of Swing Options},
  journal = {Mathematical Finance},
  year    = {2008},
  volume  = {18},
  number  = {2},
  pages   = {239--268},
  doi     = {10.1111/j.1467-9965.2007.00331.x}
}

@article{Dahlgren2005,
  author  = {Dahlgren, M.},
  title   = {A Continuous Time Model to Price Commodity-Based Swing Options},
  journal = {Review of Derivatives Research},
  year    = {2005},
  volume  = {8},
  number  = {1},
  pages   = {27--47},
  doi     = {10.1007/s11147-005-1006-9}
}

@article{ShaoXiangSong2018,
  author  = {Shao, L. and Xiang, K. and Song, Y.},
  title   = {The viscosity solutions approach to swing options pricing under a regime-switching mean-reverting model},
  journal = {Journal of Inequalities and Applications},
  year    = {2018},
  volume  = {2018},
  number  = {1},
  pages   = {317},
  doi     = {10.1186/s13660-018-1908-3}
}

@article{JakobsenKarlsen2005,
  author  = {Jakobsen, E. R. and Karlsen, K. H.},
  title   = {Continuous Dependence Estimates for Viscosity Solutions of Integro-{PDE}s},
  journal = {Journal of Differential Equations},
  year    = {2005},
  volume  = {212},
  number  = {2},
  pages   = {278--318},
  doi     = {10.1016/j.jde.2004.06.021}
}

@article{JakobsenKarlsen2006,
  author  = {Jakobsen, E. R. and Karlsen, K. H.},
  title   = {A ``Maximum Principle for Semicontinuous Functions'' Applicable to Integro-Partial Differential Equations},
  journal = {Nonlinear Differential Equations and Applications NoDEA},
  year    = {2006},
  volume  = {13},
  number  = {2},
  pages   = {137--165},
  doi     = {10.1007/s00030-005-0031-6}
}

@article{BarlesImbert2008,
  author  = {Barles, G. and Imbert, C.},
  title   = {Second-Order Elliptic Integro-Differential Equations: Viscosity Solutions' Theory Revisited},
  journal = {Annales de l'Institut Henri Poincar{\'e} C, Analyse Non Lin{\'e}aire},
  year    = {2008},
  volume  = {25},
  number  = {3},
  pages   = {567--585},
  doi     = {10.1016/j.anihpc.2007.02.007}
}

@article{BiswasJakobsenKarlsen2010,
  author  = {Biswas, I. H. and Jakobsen, E. R. and Karlsen, K. H.},
  title   = {Viscosity Solutions for a System of Integro-{PDE}s and Connections to Optimal Switching and Control of Jump-Diffusion Processes},
  journal = {Applied Mathematics and Optimization},
  year    = {2010},
  volume  = {62},
  number  = {1},
  pages   = {47--80},
  doi     = {10.1007/s00245-009-9095-8}
}

@article{Seydel2009,
  author  = {Seydel, R. C.},
  title   = {Existence and Uniqueness of Viscosity Solutions for {QVI} Associated with Impulse Control of Jump-Diffusions},
  journal = {Stochastic Processes and their Applications},
  year    = {2009},
  volume  = {119},
  number  = {10},
  pages   = {3719--3748},
  doi     = {10.1016/j.spa.2009.07.004}
}

@article{cheb,
author = {Glau, K. and Mahlstedt, M. and P{\"o}tz, C.},
title = {A New Approach for {A}merican Option Pricing: The Dynamic {C}hebyshev Method},
journal = {SIAM Journal on Scientific Computing},
volume = {41},
number = {1},
pages = {B153-B180},
year = {2019},
doi = {10.1137/18M1193001},
}

@article{Zhang2010AnEP,
  title={An efficient pricing algorithm for swing options based on {F}ourier cosine expansions},
  author={Zhang, B. and Oosterlee, C.~W.},
  journal={Journal of Computational Finance},
volume={16},
number={4},
pages={3--34},
  year={2013},
  OPTurl={https://api.semanticscholar.org/CorpusID:14444217},
doi={10.21314/JCF.2013.268}
}

@article{Kjaer,
title = {Pricing of swing options in a mean reverting model with jumps},
author={Kjaer, M.},
journal= {Applied Mathematical Finance},
volume= {15},
number={5},
pages={479--502},
year={2008},
doi = {10.1080/13504860802170556},
optURL = {  https://doi.org/10.1080/13504860802170556}
}
	
\end{document}